\documentclass[lettersize,journal]{IEEEtran}
\usepackage{amsmath,amsfonts, amsthm}
\usepackage{amssymb}
\usepackage{algorithmic}
\usepackage{algorithm}
\usepackage{array}
\usepackage[caption=false,font=normalsize,labelfont=sf,textfont=sf]{subfig}
\usepackage{textcomp}
\usepackage{stfloats}
\usepackage{url}
\usepackage{verbatim}
\usepackage{graphicx}
\usepackage{cite}
\usepackage{mathrsfs}
\usepackage{stmaryrd}
\usepackage{booktabs}
\usepackage{makecell}
\usepackage{multirow}

\begin{document}

\title{Modulo Sampling via Neural Estimation\\ and Difference-Based Correction}

\author{Zhiwei Liang and Sander Wahls,~\IEEEmembership{Senior Member,~IEEE}
\thanks{Zhiwei Liang and Sander Wahls are with the Institute of Industrial Information Technology, Karlsruhe Institute of Technology, Germany. (E-mail: zhiwei.liang@kit.edu)}
\thanks{Manuscript received xxxx, 2026.}}

\markboth{Journal of \LaTeX\ Class Files,~Vol.~14, No.~8, month~2026}%
{Shell \MakeLowercase{\textit{et al.}}: A Sample Article Using IEEEtran.cls for IEEE Journals}


\maketitle

\begin{abstract}
Modulo sampling enables the digitization of analog signals whose amplitudes exceed the input range of conventional analog-to-digital converters (ADCs).
This is achieved by folding the signals into a pre-defined interval prior to sampling.
However, robust recovery of the original signal from noisy modulo samples remains challenging for existing methods at low sampling rates.
Even computationally intensive algorithms may struggle in this regime.
To further reduce sampling rates while being computationally efficient, this paper proposes a hybrid recovery framework that combines a lightweight neural estimator with deterministic model-based correction.
The neural estimator provides coarse residue estimates that need only fall within the success region of the subsequent correction algorithm.
Specifically, the Projected Difference-Domain Correction (PDDC) algorithm is proposed to correct residue estimation errors in the difference domain by exploiting a Bernstein-type inequality.
A least-squares (LS) anti-differencing algorithm is then proposed to recover the entire residue sequence using binomial basis functions.
Sufficient conditions are derived for both PDDC and the LS-based anti-differencing algorithm, characterizing the error tolerance of the proposed recovery scheme.
Numerical experiments demonstrate that the proposed algorithm achieves superior reconstruction accuracy compared with the evaluated baseline methods, particularly at low oversampling factors.
Furthermore, by relaxing the accuracy requirements on the neural estimator, the proposed correction algorithm enables robust recovery across different noise levels, signal models, signal lengths, and folding rates using a single lightweight neural network with approximately 9.8K trainable parameters, without retraining for individual configurations.
\end{abstract}


\section{Introduction}
\IEEEPARstart{S}{ignals} with a high dynamic range pose a fundamental challenge to conventional analog-to-digital converters (ADCs).
When the input amplitude exceeds the threshold of an ADC, clipping occurs, resulting in information loss.
Extending the ADC input range while maintaining the quantization resolution generally requires more quantization bits, leading to increased circuit complexity and power consumption.
Conversely, extending the ADC input range with a fixed number of quantization bits reduces the amplitude resolution.
Therefore, conventional ADCs face an inherent trade-off between input range and resolution under a fixed bit budget.
To address this limitation, the modulo sampling framework \cite{us-alg} employs an analog modulo operation with a pre-defined threshold before the signal enters an ADC, thereby avoiding clipping.
This reduces the required ADC input range and allows the available quantization bits to be used more efficiently.
Subsequently, a digital unfolding algorithm reconstructs the original high-dynamic-range signal from the acquired oversampled modulo samples.

Many investigations on modulo sampling have emerged in recent years.
On the theoretical side, it was first proven in \cite{on_us,prediction_based} that a bandlimited signal can be uniquely identified from its noiseless modulo samples at any sampling rate above the Nyquist rate.
More recently, \cite{stable_us} showed that the recovery from modulo samples is stable only under an a priori bound on the input energy.
On the hardware side, analog modulo operation has been demonstrated by different architectures, including FPGA-based \cite{fpga}, microcontroller-based \cite{microcontroller1, microcontroller2}, and through uncontrolled feedback loops \cite{fp_alg}.
In addition, modulo sampling has also been adopted in various applications, such as audio acquisition \cite{audio}, MIMO communication \cite{mimo}, fiber-optics transmission \cite{fiber1,fiber2} and radar systems \cite{radar1, hod_se}. 

The recovery problem for modulo sampling is to unfold the noisy modulo samples robustly at low computational cost and near the Nyquist sampling rate, where the noise mainly originates from practical hardware restrictions such as quantization and non-idealities.  
Many recovery algorithms have emerged in recent years to achieve this goal.
One recovery strategy is based on high-order differences in the time domain \cite{us-alg,rsod}, which essentially builds on the commutativity between finite differences and modulo operation under sufficient oversampling.
Another representative recovery strategy exploits out-of-band frequencies in the Fourier domain \cite{fp_alg,b2r2,stft_based}, with some variants additionally leveraging the sparsity of the first-order difference of residues \cite{lasso_b2r2,cs_based,omp}.
Hybrid algorithms combining time and Fourier domains have also been investigated \cite{hod_fp,hod_se}.
More recently, learning-based recovery algorithms have been proposed to further reduce sampling rates, including end-to-end learning \cite{munet}, coarse-to-fine learning \cite{cofmo} and algorithm unrolling \cite{msquid}.
Beyond these, diverse recovery approaches have also been explored, such as prediction-based \cite{prediction_based}, wavelet-based \cite{wavelet} and iterative projection-based methods \cite{iter_sis}.
Additionally, several hardware-aware algorithms have been developed to account for the practical nonidealities, such as hysteresis \cite{surprise_hysteresis,generalized_hysteresis} and finite operational bandwidth \cite{local_average}.
Moreover, the developments in modulo sampling research also include multi-channel architectures \cite{crt1, crt2, crt+hod, 6k+4, two-channel}, one-bit acquisition schemes \cite{1bit1,1bit2} and recovery approaches using one-bit side information that identifies the locations of the folding events \cite{stft_based, cs_based, omp}.

This work focuses on one-channel modulo sampling without one-bit side information.
Despite the above progress, most existing algorithms either involve intensive computation (e.g., iterative projected-gradient optimization \cite{b2r2}) or operate at high sampling rate (e.g., the US-Alg based on high-order differences \cite{us-alg}).
More recently, the RSoD algorithm \cite{rsod} improved the US-Alg by tightening the forward-difference bound of a bandlimited signal.
It is computationally efficient and gives a sufficient condition (i.e., oversampling by a factor higher than three)  for the recovery in a noiseless setting.
However, it still requires high oversampling in practice at high folding rates and suffers from error propagation in the low signal-to-noise ratio (SNR) regime due to the second-order difference operation.

In this paper, we aim to develop a robust and computationally efficient recovery algorithm that operates closer to the Nyquist rate, particularly in regimes where existing algorithms struggle.
To this end, we propose a recovery framework that combines a lightweight neural network (NN) with a correction step.
The key insight is that instead of recovering the residue sequence exactly, the neural network only needs to provide a coarse estimation that falls in the success region of the correction algorithm.
The correction algorithm then deterministically eliminates the estimation errors by exploiting the signal bandwidth and modulo-lattice constraint.
This task separation shifts the reliance from purely learning-based recovery to model-based correction, thus enabling lightweight network architectures while retaining recovery guarantees.
Furthermore, as the broad error tolerance of the proposed correction scheme relaxes the accuracy requirement on the neural estimator, the trained estimators can therefore provide correctable estimates across various folding rates, oversampling factors, noise levels, and signal models without retraining.
The main contributions of our work are summarized as follows:
\begin{itemize}
    \item A hybrid recovery framework is developed to robustly unfold noisy modulo samples at low sampling rates, requiring only a lightweight NN for coarse estimation.
    \item A Projected Difference-Domain Correction (PDDC) algorithm is proposed to eliminate the neural estimation errors in the higher-order difference domain. 
    \item A least-squares-based (LS-based) anti-differencing algorithm is proposed to jointly estimate all necessary boundary values from the entire signal block.
\end{itemize}
The simulation results show the robustness of the proposed framework across various noise levels and high folding rates.
Moreover, the proposed recovery framework achieves a superior trade-off between sampling rate and computational efficiency compared with existing algorithms. 

The rest of this paper is organized as follows.
Section II formulates the problem to be investigated in this paper.
Section III introduces the recovery framework, including the sufficient conditions for a guaranteed recovery.
Then, the simulation setup and results are presented in Section IV.
Finally, the paper is concluded in Section V.

\textit{Notations:} 
$\mathbb{N},\mathbb{Z},\mathbb{Z^{+}},\mathbb{R}$ denote natural numbers, integers, positive integers and real numbers, respectively, with $\mathbb{N}={0,1,2,\ldots}$.
Sequences, vectors and matrices are indexed starting from zero unless specified otherwise.
Bold lowercase letters denote vectors, whereas bold uppercase letters denote matrices.
The Moore–Penrose pseudoinverse of a matrix $\mathbf{A}\in\mathbb{R}^{m\times n}$ is denoted by $\mathbf{A}^ \dagger$.
Floor rounding is denoted by $\lfloor \cdot \rfloor$, and the fractional part of $f$ is defined as $\llbracket f \rrbracket := f-\left\lfloor f\right\rfloor$.
Continuous-time signals are written as $f(t),\ t\in\mathbb{R}$, with their discrete-time samples $f[k],\ k\in\mathbb{Z}$.
The infinity norm is defined as $\Vert f \Vert_\infty=\inf\{c_0\geq0:\vert f(t)\vert\leq c_0, \forall t\}$ for a continuous function, and $\Vert \mathbf{x} \Vert_\infty=\max_k\vert x[k]\vert$ for a finite-dimensional vector.
The Euclidean norm of a finite-dimensional vector is denoted by $\Vert \mathbf x \Vert_2=\sqrt{\sum_k \vert x[k]\vert^2 }$.
The discrete binomial basis functions are defined as
\begin{align}
    b_j[k]\triangleq \binom{k}{j}
=\frac{k(k-1)\cdots(k-j+1)}{j!},
\qquad j\in\mathbb{N},
\label{eq:binomial_def}
\end{align}
with $b_0[k]=1$ and $b_j[k]=0$ for $j<0$, where $k\in\mathbb{Z}$ is the sample index and $j$ is the basis order.
The first-order difference operator on a sequence is denoted by 
\begin{align}
(\Delta f)[k]=f[k+1]-f[k],
\end{align}
and the $N$th-order difference is generated by successively applying the first-order difference:
\begin{align}
\Delta ^Nf=\Delta^{N-1}\left(\Delta f\right).
\end{align}
The cumulative sum operator $\operatorname{S}$ is defined as 
\begin{align}
    \left(\operatorname{S}(f)\right)[k]=\sum_{m=0}^{k-1}f[m], \qquad k\in\mathbb{Z^{+}},
\end{align}
with the default boundary condition $\left(\operatorname{S}(f)\right)[0]=0$.
The operator $\operatorname{Round_{2\lambda}}(\cdot)$ denotes rounding to the nearest element of $2\lambda\mathbb{Z}$.
The Fourier transform of a function $f(t)$ is $X(\omega)=\int_\mathbb{R}f(t)e^{-j\omega t}dt$.
We use $B_{\omega_m}$ to denote the space of bounded continuous-time functions whose Fourier transforms are supported on $[-\omega_m,\omega_m]$.

\section{Problem Formulation}
In the modulo sampling framework \cite{us-alg}, we consider a real-valued bandlimited signal $\gamma(t)\in B_{\omega_m}$ with peak amplitude $\Vert \gamma(t)\Vert_\infty\leq\beta_g$, sampled uniformly at $\omega_s=2\pi/T_s$.
To avoid clipping, $\gamma(t)$ is folded into the ADC's dynamic range $[-\lambda, \lambda)$ before digitization by an analog modulo operation
\begin{equation}
\mathscr{M}_\lambda: \gamma \mapsto y=2 \lambda\left(\left\llbracket \frac{\gamma}{2\lambda}+\frac{1}{2} \right\rrbracket- \frac{1}{2}\right).
\label{modulo_operation}
\end{equation}
The unfolded samples $\gamma[k]$ and modulo samples $y[k]$ of $\gamma(t)$ are defined as
\begin{equation}
    \gamma[k] = \gamma(kT_s), \quad
    y[k] = y(kT_s) =\mathscr{M}_\lambda\left(\gamma(kT_s)\right).
\end{equation}

\begin{figure}[htbh]
    \centering
    \includegraphics[width=0.5\textwidth]{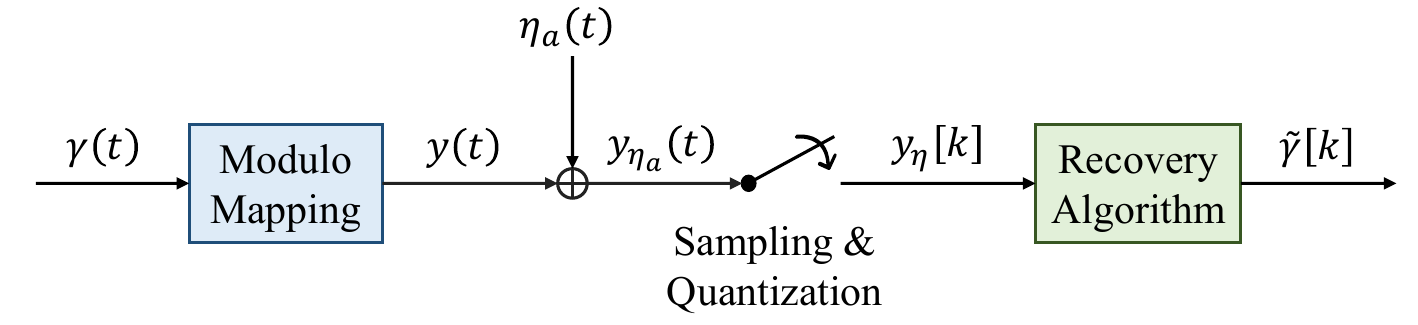}
    \vspace{-6mm}\caption{System model of a practical modulo ADC.
    The bandlimited input signal $\gamma(t)$ is first folded by a modulo circuit, whose analog noise $\eta_a(t)$ corrupts the ideal modulo output $y(t)$, yielding $y_{\eta_a}(t)$.
    After sampling and quantization, the noisy modulo samples $y_\eta[k]$ are obtained, from which the unfolded samples $\tilde{\gamma}_[k]$ are digitally recovered.}
    \label{fig:mod_sampling}
\end{figure}

Fig. \ref{fig:mod_sampling} illustrates the abstract architecture of a modulo ADC.
In practice, the acquired modulo samples are affected by various hardware nonidealities, including analog noise $\eta_a(t)$ introduced by the modulo circuit, sampling jitter, and quantization noise \cite{fp_alg, rsod, 6k+4}.
Let $\eta[k]$ denote the aggregate discrete-time noise.
The resulting noisy modulo samples can then be written as
\begin{equation}
y_\eta[k] = \mathscr{M}_\lambda\left( \gamma(kT_s)\right)+\eta[k]=y[k]+\eta[k].
\label{eq:noisy_mod_samples}
\end{equation}
In this paper, we define the normalized signal amplitude $\rho$ and noise level $\rho_\eta$ relative to the modulo threshold $\lambda$ as
\begin{align}
    \rho\triangleq\frac{\Vert \gamma(t)\Vert_\infty}{\lambda}, \qquad \rho_\eta\triangleq\frac{\Vert \eta[k] \Vert_\infty}{\lambda}.
\end{align}

The aim of a recovery algorithm is to recover the unfolded samples $\gamma[k]$ robustly from $y_\eta[k]$ under a low sampling rate $\omega_s$, or equivalently, a small oversampling factor
\begin{equation}
\mathrm{OF}=\frac{\omega_s}{2\omega_m}\geq1,
\end{equation}
where $2\omega_m$ is the Nyquist rate of $\gamma(t)$.

\section{Proposed Recovery Scheme}
\subsection{Overview of the Proposed Recovery Scheme}
\begin{figure*}[!t]
    \centering
    \includegraphics[width=0.98\textwidth]{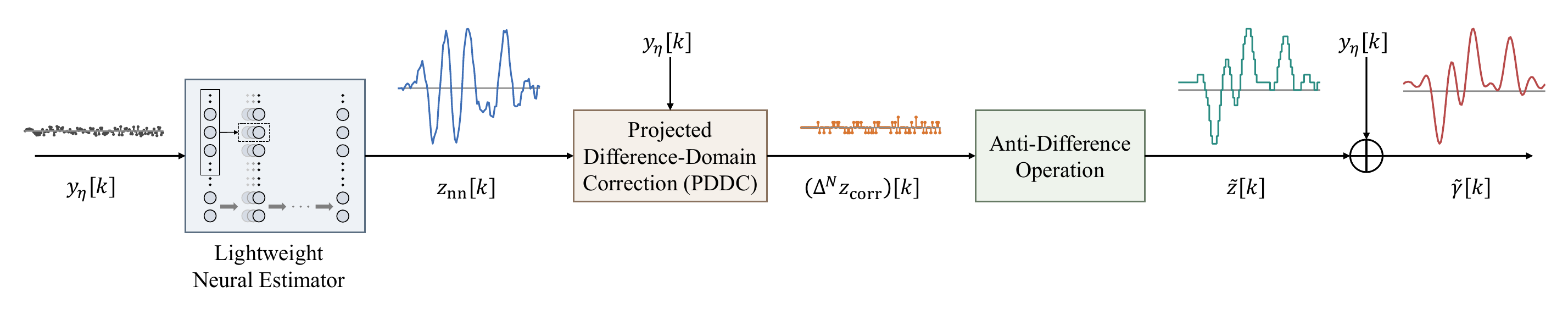}
    \vspace{-3mm}\caption{Proposed modulo recovery framework.
    The neural estimator produces a coarse residue estimate. Knowing the bandwidth of $\gamma(t)$, PDDC recovers the residues in the difference domain robustly under a sufficiently high sampling rate. The entire residue sequence is then obtained by an anti-difference operation, which finally reconstructs the original digital signal by adding the modulo samples.}
    \label{fig:recovery_framework}
\end{figure*}

With the goal of reliably recovering $\gamma[k]$ at low oversampling factor, we propose a recovery scheme that hybridizes neural estimation and time-domain correction.
The recovery framework is illustrated in Fig. \ref{fig:recovery_framework}.
In particular, the neural network merely has to provide a coarse estimate $z_\mathrm{nn}[k]$ of the true residues
 \begin{equation}
      z[k]:=\gamma[k]-y[k]
     =\gamma[k]-(y_\eta[k]-\eta[k])\in 2\lambda\mathbb{Z}.
     \label{eq:mod_decomp}
 \end{equation}
When the estimation errors in $z_\mathrm{nn}[k]$ are sufficiently small and the oversampling factor is sufficiently large, the subsequent Projected Difference-Domain Correction (PDDC) robustly eliminates these errors in the difference domain and yields $(\Delta^Nz_\mathrm{corr})[k]$ by utilizing a $N$th-order difference operator and the known normalized bandwidth of $\gamma[k]$, i.e., $\Omega_m=2\pi\omega_m/\omega_s$.
Finally, the entire residue sequence $\tilde{z}[k]$ is recovered by the LS-based anti-differencing.
The output signal of the complete recovery scheme can be expressed as
  \begin{equation}
      \tilde{\gamma}[k]= \tilde{z}[k]+y_\eta[k], \quad \mathrm{where}\ \tilde{z}[k] \in2\lambda\mathbb{Z}.
      \label{eq:gamma_recover}
 \end{equation}

\subsection{Learning-Based Coarse Estimation}
In this section, we introduce a simple and lightweight convolutional neural network (CNN) as a coarse residue estimator. Prior work has shown that noiseless modulo samples can be unfolded accurately using a CNN with millions of trainable parameters \cite{munet}.
Motivated by this finding, we shift the learning objective from accurate end-to-end unfolding to coarse estimation for subsequent correction.
This reduces the accuracy requirements on the neural estimator, enabling a lightweight structure to support reliable recovery in the presence of noise.

The proposed neural estimator adopts a one-dimensional architecture based on ResNet \cite{resnet} to facilitate gradient propagation and effective feature learning, as illustrated in Table~\ref{tab:nn_architecture}.
Specifically, large kernels with fewer channels are used in early stages to enlarge receptive fields, while small kernels of size $3\times1$ are used in deep blocks to reduce computational complexity. 
Each residual block (i.e., Res1$\_$1, Res1$\_$2...) consists of three convolutional layers.
The input of each block is added to the output via a shortcut connection.
Batch normalization and ReLU activation are applied after each intermediate convolutional layer throughout the model.
The size of the neural estimator is controlled by the base channel width $c$, with typical values of $2,4,8,16,\ldots$. 

Similar to \cite{munet}, the model is trained by minimizing the mean squared error (MSE) loss between the true residue $z[k]$ and the estimated residue $z_\mathrm{nn}[k]$, which can be expressed as
\begin{align}
    \mathcal{L}(\mathbf z,\mathbf{z}_\mathrm{nn})=\frac{1}{L}\sum_{k=0}^{L-1}\left(z[k]-z_\mathrm{nn}[k]\right)^2,
    \label{eq:mse_loss}
\end{align}
where $L$ is the signal length.

As the model employs a fully convolutional architecture without pooling and uses unit kernel stride with length-preserving padding, it is able to process input sequences of various lengths while preserving their lengths at the output.

\begin{table}[t]
\centering
\caption{Architecture of the proposed neural estimator}
\label{tab:nn_architecture}
\renewcommand{\arraystretch}{1.32}
\setlength{\tabcolsep}{8pt}
\begin{tabular}{c|c}
\hline
Stage 
& \makecell{Configuration\\$\left[\mathrm{kernel \ size, \ \# \ channels}\right]$} \\
\hline
conv1
& $15\times1,\,c$\\
\hline

Res1$\_$x
&
$\left[
\begin{array}{c}
13\times1,\,c\\
11\times1,\,c\\
9\times1,\,c
\end{array}
\right]\times2$\\
\hline

Res2$\_$x
&
$\left[
\begin{array}{c}
9\times1,\,2c\\
7\times1,\,2c\\
5\times1,\,2c
\end{array}
\right]\times3$\\
\hline

Res3$\_$x
&
$\left[
\begin{array}{c}
3\times1,\,4c\\
3\times1,\,4c\\
3\times1,\,4c
\end{array}
\right]\times2$\\
\hline

conv5
& $1\times1,\,2c$\\
\hline

conv6
& $1\times1,\,c$\\
\hline

conv7
& $1\times1,\,1$\\
\hline
\end{tabular}
\end{table}

\subsection{Projected Difference-Domain Correction (PDDC)}
In our proposed recovery framework, the goal of the neural network is to generate a coarse estimation $z_\mathrm{nn}[k]$ of the ground truth $z[k]$.
It turns out that the estimation error can be eliminated under certain conditions by exploiting the signal bandwidth and the modular decomposition property \eqref{eq:mod_decomp} from \cite[Proposition 1]{us-alg}.

In this section, we introduce the Projected Difference-Domain Correction (PDDC) algorithm that exactly recovers the higher-order difference of the residues (i.e., $(\Delta^Nz)[k]$) of a bandlimited signal from its neural estimates $z_\mathrm{nn}[k]$ and noisy modulo samples $y_\eta[k]$.
Moreover, a sufficient condition for successful correction is derived.

To this end, we first define the recovery error
\begin{align}
    e[k]=\gamma[k]-\tilde{\gamma}[k],
    \label{eq:recovery_error}
\end{align}
where $\tilde{\gamma}[k]=y_\eta[k]+\tilde{z}[k]$ is recovered from noisy modulo samples defined in (\ref{eq:noisy_mod_samples}), and $\tilde{z}[k]\in\mathbb{R}$ denotes the recovered residues.
The following proposition provides a sufficient condition to eliminate $e[k]$ in the difference domain.

\noindent \textbf{Proposition 1} (Difference-Domain Residue Correction): Let $\gamma(t)$ be an arbitrary signal. 
If the recovery error satisfies
  \begin{equation}
\Vert\left(\Delta^Ne\right)[k]\Vert_\infty<\lambda-2^N\Vert\eta[k]\Vert_\infty,
\label{eq:strict_cond}
 \end{equation}
then the true residue in the difference domain can be recovered by
  \begin{equation}
\left(\Delta^Nz\right)[k]=\operatorname{Round_{2\lambda}}\left((\Delta^N\tilde{z})[k]\right).
\label{eq:Prop1}
 \end{equation}

\begin{proof}
We first write $\tilde{z}[k]$ and $z[k]$ in terms of the estimation error and noise using \eqref{eq:noisy_mod_samples}, \eqref{eq:mod_decomp} and \eqref{eq:gamma_recover}:
  \begin{align}
\tilde{\gamma}[k]&=\gamma[k]-e[k] \nonumber \\
  \iff \tilde{z}[k]+(y[k]+\eta[k])&= z[k]+y[k]-e[k] \nonumber \\
 \iff \tilde{z}[k]&=z[k]-(e[k]+\eta[k]).
  \end{align}
Applying $N$th-order difference operator on both sides gives
  \begin{align}
\left(\Delta^N\tilde{z}\right)[k]&=\left(\Delta^Nz\right)[k]-\left(\Delta^N(e+\eta)\right)[k].
  \end{align}
Then applying the rounding operator  $\operatorname{Round_{2\lambda}}(\cdot)$ on both sides gives
\begin{align}
        &\operatorname{Round_{2\lambda}}\left((\Delta^N\tilde{z})[k]\right)\nonumber\\
       &=\operatorname{Round_{2\lambda}}\left((\Delta^Nz)[k]-\left(\Delta^N(e+\eta)\right)[k]\right)\nonumber\\
       &=(\Delta^Nz)[k]-\operatorname{Round_{2\lambda}}\left(\left(\Delta^N(e+\eta)\right)[k]\right),
       \label{eq:round_prop1}
\end{align}
where the second equation follows from $(\Delta^Nz)[k]\in2\lambda\mathbb{Z}$ and the fact that $\operatorname{Round}_{2\lambda}(x+m)=\operatorname{Round}_{2\lambda}(x)+m$ for any $m\in2\lambda\mathbb{Z}$.
Using the triangle inequality, we have
\begin{align}
    \Vert\Delta^N (e[k]+\eta[k])\Vert_\infty &=\Vert(\Delta^N e)[k]+(\Delta^N\eta)[k]\Vert_\infty \nonumber\\
    &\leq \Vert(\Delta^N e)[k]\Vert_\infty+\Vert(\Delta^N \eta)[k]\Vert_\infty \nonumber\\
    &\leq\Vert(\Delta^N e)[k]\Vert_\infty+2^N\Vert \eta[k]\Vert_\infty,
\end{align}
where we used 
\begin{align}
    \Vert(\Delta \eta)[k]\Vert_\infty &=\Vert \eta[k+1]-\eta[k] \Vert_\infty \nonumber \\
    &\leq \Vert\eta[k+1]\Vert_\infty+\Vert\eta[k]\Vert_\infty =2\Vert\eta[k]\Vert_\infty.
\end{align}
Since $\Vert(\Delta^N e)[k]\Vert_\infty+2^N\Vert \eta[k]\Vert_\infty<\lambda$ by assumption, we obtain $\operatorname{Round_{2\lambda}}(\Delta^N(e[k]+\eta[k]))=0$, which consequently proves the result in (\ref{eq:Prop1}) using \eqref{eq:round_prop1}.
\end{proof}

Proposition 1 provides a sufficient condition for the reliable recovery of $(\Delta^Nz)[k]$ from an erroneous estimate of any signal $\gamma(t)$.
After proper anti-differencing, $z[k]$ can be recovered up to a constant $2\lambda m$, which finally leads to the recovered signal
\begin{equation}
    \tilde{\gamma}[k]=y_\eta[k]+\tilde{z}[k]=\gamma[k]+\eta[k]+2\lambda m,
\end{equation}
where $m\in \mathbb{Z}$ arises due to the ambiguity inherent to the modulo operation.
This ambiguity has no impact on recovering $(\Delta^Nz)[k]$ because it lies in the kernel of $\Delta^N(\cdot)$.

Therefore, exact recovery up to additive $2\lambda m$ is achieved in noiseless case (i.e., $\eta[k]=0$), since the signal recovery error is entirely determined by the residue estimation error that can be eliminated in the difference domain.
In the presence of noise, the recovery error is exclusively due to the measurement noise $\eta[k]$ after correction.

Furthermore, if the input signal $\gamma(t)$ is bandlimited with known angular bandwidth $\omega_m$, the result in Proposition 1 can be extended to establish a bound on recovery error $\Vert e[k] \Vert_\infty$ for the reliable recovery of $(\Delta^Nz)[k]$, where a higher sampling rate on $\gamma(t)$ and a lower noise bound $\Vert\eta[k]\Vert_\infty$ lead to a larger admissible $\Vert e[k] \Vert_\infty$.

The key insight is: given a sufficiently high sampling rate, the recovery error after bandlimited projection can be eliminated in its difference domain (by using higher-order difference operator) after rounding to $2\lambda\mathbb{Z}$.
To obtain a bandlimited recovery error, an ideal digital low-pass filter with cut-off frequency $\Omega_m$, denoted by $\operatorname{LPF}(\cdot,\Omega_m)$, is applied to the recovered signal $\gamma_\mathrm{nn}[k]=\mathrm{z_{nn}}[k]+y_\eta[k]$, yielding ${\gamma}_{\mathrm{nn},\Omega_m}[k]$.
Now that ${\gamma}_{\mathrm{nn},\Omega_m}[k]$ and $\gamma[k]$ are both bandlimited to $\Omega_m$, the recovery error
\begin{equation}
    e_{\Omega_m}[k]=\gamma[k]
    -{\gamma}_{\mathrm{nn},\Omega_m}[k]
    \label{eq:bl_error}
\end{equation}
is thus bandlimited to $\Omega_m$ as well.
Since constant offsets lie in the kernel of $\Delta^N(\cdot)$, we define the normalized offset-aligned estimation error
\begin{align}
    \rho_\mathrm{e} \triangleq \frac{1}{\lambda}\inf_{c\in\mathbb{R}} \Vert  e_{\omega_m}(t)-c\Vert_\infty=\frac{\Vert e_{\omega_m,a}(t)\Vert_\infty}{\lambda},
\end{align}
where $e_{\omega_m}(t)$ is the unique bandlimited continuous-time representation of $e_{\Omega_m}[k]$, and $e_{\omega_m,a}(t)$ denotes the aligned estimation error obtained by removing the optimal constant offset.
Then, the following theorem provides a sufficient condition on $\rho_\mathrm{e}$ for the recovery of $(\Delta^Nz)[k]$.

\noindent \textbf{Theorem 1} (Projected Difference-Domain Correction):
Let $\gamma(t)\in B_{\omega_m}$.
For noisy modulo samples of the form \eqref{eq:noisy_mod_samples} with noise bounded by  $\Vert\eta[k]\Vert_\infty$, a sufficient condition for the perfect recovery of $(\Delta^Nz)[k]$ using Algorithm \ref{alg1} is that
\begin{equation}
\rho_\mathrm{e}<\frac{1-2^N \rho_\eta}{(2\sin{(T_s\omega_m/2)})^N}.
\label{eq:suff_e}
\end{equation}

\begin{proof}
    Similar to the proof of Proposition 1, it holds that
    \begin{align}
        &\operatorname{Round_{2\lambda}}\left((\Delta^N\tilde{z})[k]\right) \notag \\
        &=(\Delta^Nz)[k]-\operatorname{Round_{2\lambda}}\left(\Delta^N (e_{\Omega_m}[k]+\eta[k])\right).
    \label{eq:round_e}
    \end{align}
    Using the triangle inequality and the forward-difference bound
    \begin{align}
        \Vert (\Delta^N\gamma)[k] \Vert_\infty\leq\left(2\sin\left(\frac{T_s\omega_m}{2}\right)\right)^N\Vert\gamma(t)\Vert_\infty
    \end{align}
    derived for arbitrary bandlimited signals $\gamma(t)$ in \cite[Lemma 1]{rsod}, we have
        \begin{align}
        &\quad\Vert \Delta^N(e_{\Omega_m}[k]+\eta[k])\Vert_\infty \nonumber  \\
        &= \Vert (\Delta^Ne_{\Omega_m,a})[k]+(\Delta^N\eta)[k]\Vert_\infty \nonumber  \\
        &\leq \Vert (\Delta^Ne_{\Omega_m,a})[k]\Vert_\infty+\Vert (\Delta^N\eta)[k]\Vert_\infty \nonumber \\
        &\leq\left(2\sin{(T_s\omega_m/2)}\right)^N\Vert e_{\omega_m,a}(t)\Vert_\infty+2^N\Vert \eta[k] \Vert_\infty,
    \label{eq:norm_bound}
    \end{align}
    where $e_{\Omega_m,a}[k]$ denotes the samples of $e_{\omega_m,a}(t)$ taken at intervals of $T_s$.
    The first equality holds because constant offsets lie in the kernel of $\Delta^N(\cdot)$.
    Then if \eqref{eq:suff_e} is satisfied, \eqref{eq:norm_bound} yields
    \begin{equation}
    \Vert\Delta^N\left(e_{\Omega_m}[k]+\eta[k]\right)\Vert_\infty<\lambda,
    \end{equation}
    which leads \eqref{eq:round_e} to  $(\Delta^Nz)[k]=\operatorname{Round_{2\lambda}}\left((\Delta^N\tilde{z})[k]\right)$.
\end{proof}

We notice that the sufficient condition is on the estimation error after offset alignment (i.e. $e_{\omega_m,a}(t)$), rather than $e_{\omega_m}(t)$. Also, note that the sufficient bound is only applicable when $2^N\rho_\eta<1$.

Furthermore, this sufficient bound reveals a tradeoff in selecting the difference order of $\Delta^N(\cdot)$.
On one hand, for $\mathrm{OF}>3$, higher $N$ suppresses the bandlimited estimation error in the difference domain, since $2\sin{(T_s\omega_m/2)}=2\sin{\frac{\pi}{2\times \mathrm{OF}}}<1$.
This allows a larger admissible error bound before applying $\Delta^N(\cdot)$.
On the other hand, the peak noise amplitude is amplified by a factor of up to $2^N$ after applying $\Delta^N(\cdot)$, which leads to a smaller admissible estimation error bound.
Therefore, the choice of $N$ balances the attenuation of the bandlimited estimation error against the noise amplification.

For comparison, the sufficient condition in \cite{rsod} for recovering $\Delta^N z$ is
\begin{align}
    \rho<\frac{1-2^N\rho_\eta}{(2\sin{(T_s\omega_m/2)})^N}.
    \label{eq:rsod_suff_bound}
\end{align}
It has the same right-hand side as \eqref{eq:suff_e}, but the latter constrains the normalized aligned estimation error $\rho_e$ instead of the folding rate $\rho$.
Therefore, the proposed sufficient condition \eqref{eq:suff_e} depends on the estimation accuracy rather than directly on the dynamic range of $\gamma(t)$.
This also motivates the use of the MSE loss for training the neural estimator, as it penalizes large estimation errors more heavily, thereby helping to satisfy the sufficient condition on $\rho_e$.
When $\rho_e<\rho$, the condition \eqref{eq:suff_e} is less restrictive, potentially allowing exact recovery of $\Delta^N z$ at lower sampling rates.

\begin{algorithm}[t]
\caption{Projected Difference-Domain Correction}\label{alg:DBR}
\begin{algorithmic}[1]
\STATE \textbf{Input:} $z_\mathrm{nn}[k]\in\mathbb R, \lambda, N, \Omega_m,  \mathrm{and} \ y_\eta[k]$.
\STATE \textbf{Output:} Corrected $(\Delta^N\tilde{z})[k]$.
\STATE Compute the coarse estimate of $\gamma[k]$:
\[{\gamma}_\mathrm{nn}[k] = z_\mathrm{nn}[k]+ y_\eta[k]\]
\STATE Compute the bandlimited projection of $\gamma_\mathrm{nn}[k]$:\[{\gamma}_{\mathrm{nn},\Omega_m}[k] = \operatorname{LPF}   ({\gamma}_\mathrm{nn}[k], \Omega_m).\]
\STATE Compute the projected residue estimate: 
\[z_\mathrm{nn,proj}[k]={\gamma}_{\mathrm{nn},\Omega_m}[k]-y_\eta[k].\]
\STATE  Compute $(\Delta^Nz_\mathrm{nn,proj})[k].$
\STATE  Obtain $(\Delta^{N}\tilde{z})[k] = \operatorname{Round_{2\lambda}}\left((\Delta^Nz_\mathrm{nn,proj})[k]\right)\quad$.
\end{algorithmic}
\label{alg1}
\end{algorithm}

\subsection{Least-Squares-Based Anti-Differencing}
To recover $\gamma[k]$ from $(\Delta^Nz_\mathrm{corr})[k]$ produced by PDDC, an anti-difference operation is needed to first recover the entire residue sequence $z[k]$.
For $N=1$, simple cumulative summation recovers $z[k]$ up to a global offset in $2\lambda\mathbb{Z}$.

For $N\geq2$, the most straightforward approach in our framework is to use the first $N$ outputs of the neural residue estimator to calculate the boundary values lost due to forward differencing for a $N$th-order anti-differencing.
However, this approach heavily depends on the accuracy of the first $N$ neural residue estimates, since errors in the higher-order boundary values propagate through anti-differencing.
Alternatively, an anti-difference algorithm was proposed in \cite{us-alg}, which iteratively calculates the boundary values for inverting $\Delta^N\tilde{z}[k]$ by resolving the integer ambiguity $\kappa_n$ over a window of length $J$.
However, the required length $J$ grows with the signal dynamic range. 
Although a revised algorithm \cite{rsod} reduces the minimum required $J$, this iterative $\kappa_n$-based method remains unsuitable for short blocks, particularly at high folding rates. 

To overcome this limitation, we propose an algorithm to recover $\tilde{z}[k]$ from $(\Delta^N z_\mathrm{corr})[k]$ by solving a least-squares problem that jointly estimates all boundary values.
The residue sequence is reconstructed using binomial basis functions, which turns out to ensure that each sample lies exactly on the residue lattice $2\lambda\mathbb{Z}$ after rounding.
The proposed anti-differencing approach is summarized in Algorithm~\ref{alg:ls_antidifferencing}, and is established as follows.

We introduce column vectors to represent finite-length sequences, where $\Delta^N$ denotes the $N$th-order forward difference operator applied to elements of a vector.
For a signal of length $L$, suppose the $N$th-order difference of the residue sequence, $\Delta^N \mathbf{z}\in (2\lambda\mathbb{Z})^{L-N}$, has been exactly recovered.
Let $\mathbf{z}_0\in(2\lambda\mathbb{Z})^L$ denote the corresponding $N$th-order anti-difference obtained under zero boundary conditions:
\begin{align}
    &\mathbf{z}_0 \triangleq \operatorname{S}^{N}\left(\Delta^N\mathbf{z}\right), \mathrm{with} \nonumber \\
    &(\Delta^j \mathbf{z}_0)[0]=0,\quad \mathrm{for} \  j=0,\ldots,N-1,
\end{align}
where $\operatorname{S}^{N}$ denotes $N$ successive applications of the
cumulative sum operator $\operatorname{S}$, extended to finite-length vectors such that $\operatorname{S}:\mathbb{R}^M\rightarrow\mathbb{R}^{M+1}$.
Let $\mathbf{z}_\mathrm{nn}\in\mathbb{R}^L$ denote the estimated residue sequence by the neural network.
The null space of $\Delta^N(\cdot)$ consists of polynomial sequences of degree at most $N-1$, i.e., $P_{N-1}[k]=\sum^{N-1}_{j=0}a_jk^j$, where $a_j\in\mathbb R$, and $k=0,\ldots,L-1$.
Consequently, the true residue vector can be expressed as the sum of $\mathbf z_0$ and a polynomial component:
\begin{equation}
    \mathbf{z}=\mathbf{z}_0+\mathbf{B} \boldsymbol{\theta},
    \label{eq:general_solution_matrix}
\end{equation}
where $\mathbf{B}\in\mathbb{R}^{L\times N}$ is the binomial basis matrix with entries $ B_{k,j}=\binom{k}{j}=\frac{1}{j!}\prod_{i=0}^{j-1}(k-i)$ for $k=0,\ldots,L-1$ and $j=0,\ldots,N-1$, and $\boldsymbol{\theta}=[\theta_0, \theta_1,\ldots,\theta_{N-1}]^{\mathsf T}\in\mathbb{R}^N$ contains the polynomial coefficients.
To justify this representation, we show that the columns of $\mathbf B$ form a basis for the null space of $\Delta^N(\cdot)$ in the following. 
Applying the forward difference operator $\Delta(\cdot)$ to the $j$th column of $\mathbf B$ yields
\begin{align}
(\Delta\mathbf{B}_{:,j})[k]&=(\mathbf{B}_{:,j})[k+1]-(\mathbf{B}_{:,j})[k] \nonumber \\
&=\binom{k+1}{j}-\binom{k}{j} =\binom{k}{j-1},
\end{align}
where the last equality follows from Pascal's identity.
Successively applying $\Delta(\cdot)$ $N$ times then results in $(\Delta^N\mathbf B_{:,j})[k]=\binom{k}{j-N}=0$ for all $j=0,\ldots,N-1$.
Since the binomial basis functions are linearly independent, the columns of $\mathbf B$ thus form a basis for the $N$-dimensional null space of $\Delta^N(\cdot)$.


The anti-difference operation thus boils down to computing the coefficients $\theta_j$ of the binomial basis functions $\binom{k}{j}$ in \eqref{eq:general_solution_matrix}.
Since the modulo operator $\mathscr{M}_\lambda(\cdot)$ introduces an inherent global ambiguity up to integer multiples of $2\lambda$, only the coefficients $\theta_j$ for $j=1,\ldots,N-1$ need to be estimated, while $\theta_0$ represents the inherently unidentifiable global offset.

Given a sufficiently accurate estimate $\mathbf{z}_\mathrm{nn}$, the coefficients $\boldsymbol{\theta}$ can be recovered from $\Delta^N \mathbf z$ by exploiting the constraint $z[k]\in2\lambda\mathbb{Z}$.
To this end, we define the estimation error of the neural network for $z[k]$ as
\begin{align}
    \mathbf{e}_z\triangleq\mathbf{z}_\mathrm{nn}-\mathbf{z}
\end{align}
Plugging into \eqref{eq:general_solution_matrix} gives
\begin{align}
\mathbf{z}_\mathrm{nn}-\mathbf{z}_0=\mathbf{B}\boldsymbol{\theta}+\mathbf{e}_z.
\label{eq:theta_estimate}
\end{align}
Hence, $\boldsymbol{\theta}$ can be estimated by solving the least-squares problem:
\begin{align}
    \widehat{\boldsymbol{\theta}}=\operatorname*{arg\,min}_{\boldsymbol{\theta}} \Vert\mathbf{B}\boldsymbol{\theta}-\left(\mathbf{z}_\mathrm{nn}-\mathbf{z}_0\right)\Vert_2^2,
\label{eq:ls_problem}
\end{align}
which leads to the classical least-squares estimate
\begin{align}
\widehat{\boldsymbol{\theta}}=\mathbf{B}^ \dagger(\mathbf{z}_\mathrm{nn}-\mathbf{z}_0),
\label{eq:ls_estimate}
\end{align}
where $\mathbf{B}^ \dagger=(\mathbf{B}^{\mathsf T}\mathbf{B})^{-1}\mathbf{B}^{\mathsf T}$ is the Moore–Penrose pseudoinverse of $\mathbf{B}$.
Since constant offsets do not affect the LS estimation of $\theta_j$ for $j=1,\ldots,N-1$, we define the offset-aligned residue estimation error as
\begin{equation}
\mathbf e_{z,a}\triangleq
\mathbf e_z-c^\star\mathbf1,
\quad
c^\star=\arg\min_{c\in\mathbb R}
\Vert\mathbf e_z-c\mathbf1\Vert_\infty,
\label{eq:offset-alligned_e}
\end{equation}
where $\mathbf{1}\in\mathbb{R}^L$ denotes the all-ones vector.
Based on these preliminaries, the following Proposition 2 gives a sufficient condition to recover $z[k]$ from $(\Delta^Nz)[k]$ up to an additive global constant in $2\lambda\mathbb{Z}$.

\noindent\textbf{Proposition 2} (Least-Squares-Based Anti-Differencing):
Assume $2\leq N<L$ and that $\Delta^N\mathbf{z}$ is available.
Let $\widehat{\boldsymbol{\theta}}$ be the least-squares estimate of $\boldsymbol{\theta}$ in \eqref{eq:theta_estimate}.
The coefficients $\theta_j$, $j=1,\ldots,N-1$,
can be exactly recovered by
\begin{equation}
    \operatorname{Round}_{2\lambda}
    (\hat{\theta}_j)=\theta_j
\end{equation}
if
\begin{equation}
    \|\mathbf{e}_{z,a}\|_\infty
    <
    \min_{1\leq j\leq N-1}
    \frac{\lambda}
    {\Vert\mathbf{B}^{\dagger}_{j,:}\Vert_1},
    \label{eq:anti_difference_sufficient}
\end{equation}
where $\mathbf B^\dagger$ is the Moore–Penrose pseudoinverse of $\mathbf B$, $\mathbf{B}^{\dagger}_{j,:}$ is its $j$th row, and $\mathbf e_{z,a}$ denotes the offset-aligned residue estimation error defined in \eqref{eq:offset-alligned_e}.
 
\begin{proof}
We first prove $\boldsymbol{\theta}\in (2\lambda\mathbb{Z})^{N}$. 
On the one hand, any polynomial sequence $P_{N-1}[k]$ of degree $N-1$ can be written in the form of Newton forward expansion \cite{jordan1965calculus} as follows:
\begin{align}
    P_{N-1}[k]=\sum_{j=0}^{N-1}\binom{k}{j}\cdot\left(\Delta^j P_{N-1}\right)[0],
    \label{eq:newton_exp}
\end{align}
On the other hand, the polynomial component in \eqref{eq:general_solution_matrix} satisfies
\begin{align}
P_{N-1}[k]
=(\mathbf B\boldsymbol{\theta})[k]
=\sum_{j=0}^{N-1}\theta_j\binom{k}{j}.
\label{eq:poly_exp}
\end{align}
Comparing \eqref{eq:newton_exp} and \eqref{eq:poly_exp}, we obtain $\theta_j=(\Delta^jP_{N-1})[0]$ for $j=0,\ldots,N-1$. Since $P_{N-1}[k]=z[k]-z_0[k]\in2\lambda\mathbb Z$ and the forward difference operator preserves this lattice, it follows that $\theta_j\in2\lambda\mathbb Z$.

Then we establish the least-squares estimation under an error without offset alignment:
\begin{align}
    \widehat{\boldsymbol{\theta}}
    &= \mathbf{B}^\dagger(\mathbf{z}_\mathrm{nn}-\mathbf{z}_0) \nonumber \\
    &\overset{\eqref{eq:theta_estimate}}{=}\mathbf{B}^\dagger(\mathbf{B}\boldsymbol\theta+\mathbf{e}_z) \nonumber \\
    &=\mathbf{B}^\dagger\mathbf{B}\boldsymbol\theta+\mathbf{B}^\dagger(\mathbf{e}_{z,a}+c^\star\boldsymbol{1}) \nonumber\\
    &= \boldsymbol\theta+\mathbf{B}^\dagger\mathbf{e}_{z,a}+c^\star\mathbf{v}_0,
\label{eq:ls_theta}
\end{align}
where $\mathbf{v}_0=[1,0,...,0]^{\mathsf T}$ is a unit sequence. The last equation is due to $\mathbf{B}^\dagger\boldsymbol{1}=\mathbf{B}^\dagger \left(\mathbf{B}\mathbf{v}_0\right)=\mathbf{v}_0$.
Hence, the estimation error on $\theta_j$ is
\begin{align}
   \hat{\theta}_j-\theta_j=\mathbf{B}^\dagger_{j,:}\mathbf{e}_{z,a},  \quad j=1,...,N-1,
\end{align}
which indicates that the estimation of $\theta_j$ (for $j\geq 1$) depends merely on the offset-aligned error $\mathbf{e}_{z,a}$.
Next, using H\"older's inequality gives
\begin{align}
    \vert\hat{\theta}_j-\theta_j \vert &\leq\Vert\mathbf{B}^\dagger_{j,:}\Vert_1\cdot\Vert\mathbf{e}_{z,a}\Vert_\infty \nonumber\\
    &\overset{\eqref{eq:anti_difference_sufficient}}{<}\Vert\mathbf{B}^\dagger_{j,:}\Vert_1 \cdot \min_{1\leq l\leq N-1}
    \frac{\lambda}
    {\lVert\mathbf{B}^\dagger_{l,:}\rVert_1} \nonumber \\
    &\leq\lambda.
\end{align}
Now since $\theta_j\in2\lambda\mathbb{Z}$, we have
\begin{align}
    \operatorname{Round_{2\lambda}}(\hat{\theta}_j)=\theta_j, \quad  j=1,\ldots,N-1.
\end{align}
\end{proof}

\begin{algorithm}[t]
\caption{Least-Squares-Based Anti-Differencing}
\label{alg:ls_antidifferencing}
\begin{algorithmic}[1]
\STATE \textbf{Input:}
$\Delta^N\mathbf z\in(2\lambda\mathbb Z)^{L-N}$,
$\mathbf {z}_\mathrm{nn}\in \mathbb R^L$,
$\lambda$, and $N$.
\STATE \textbf{Output:}
$\widetilde{\mathbf z}\in(2\lambda\mathbb Z)^L$,
up to a global offset in $2\lambda\mathbb Z$.

\STATE Compute the zero-boundary solution $\mathbf z_0$, where
$\Delta^i \mathbf z_0[0]=0$ for $i=0,\ldots,N-1$:
\STATE Set $\mathbf u^{(0)}=\Delta^N \mathbf z$.
\FOR{$n=0,\ldots,N-1$}
    \STATE $\mathbf u^{(n+1)}=\operatorname{S}(\mathbf u^{(n)})$.
\ENDFOR
\STATE $\mathbf z_0=\mathbf u^{(N)}$.
\STATE Compute the least-squares estimate as in \eqref{eq:ls_estimate}:
\[
\widehat{\boldsymbol{\theta}}
=
\mathbf B^\dagger
\left(\mathbf z_\mathrm{nn}-\mathbf z_0\right).
\]

\STATE Round $\widehat{\boldsymbol{\theta}}$ element-wise to nearest $2\lambda\mathbb{Z}$:
\[
\tilde{\theta}_j
=
\operatorname{Round}_{2\lambda}
\left(\hat{\theta}_{j}\right),
\qquad j=0,\ldots,N-1.
\]

\STATE Reconstruct
\[
\widetilde{\mathbf{z}}=\mathbf z_0+\mathbf{B}\widetilde{\boldsymbol{\theta}}.
\]
\end{algorithmic}
\end{algorithm}

Due to the inherent global integer ambiguity of modulo sampling, exact recovery of $\theta_0$ is not required.
Specifically, its LS estimation error and the subsequent rounding result satisfy
\begin{align}
       \hat{\theta}_0-\theta_0&\overset{\eqref{eq:ls_theta}}{=}\mathbf{B}^\dagger_{0,:}\mathbf{e}_{z,a}+c^\star \nonumber \\
       \Longrightarrow \operatorname{Round_{2\lambda}}(\hat{\theta}_0)&=\theta_0+2m\lambda,
\end{align}
where $2m\lambda=\operatorname{Round_{2\lambda}}\left(\mathbf{B}^\dagger_{0,:}\mathbf{e}_{z,a}+c^\star\right)$ for some $m\in \mathbb Z$.
Thus, rounding $\hat{\theta}_0$ introduces only a global offset of $2m\lambda$ in the recovered residue vector.
Consequently, Algorithm~\ref{alg:ls_antidifferencing} outputs $\widetilde{\mathbf{z}}=\mathbf z + 2\lambda m\mathbf 1$.
The key insight underlying this anti-differencing approach is that the $2\lambda\mathbb{Z}$ lattice structure imposed by the modulo operation provides a strong prior to correct the residue sequence $\mathbf{z}$ from its neural estimates with high error tolerance.
The following corollary characterizes how the admissible estimation error scales with the signal length $L$.

\noindent\textbf{Corollary 1} (Asymptotic Scaling of the Error Tolerance).
\label{cor:error_asymptotic}
Let $\mathbf B\in\mathbb R^{L\times N}$ be the binomial basis matrix with $B_{k,j}=\binom{k}{j}$, as defined in (\ref{eq:general_solution_matrix}).
For any fixed $N\geq2$ with $N<L$,
\begin{equation}
    \Vert\mathbf B^\dagger_{j,:}\Vert_1
    =
    O\!\left(L^{-j}\right),
    \qquad j=1,\ldots,N-1.
\end{equation}

The proof is in Appendix A.
Consequently, the admissible bound on offset-aligned estimation error $\lVert\mathbf{e}_{z,a}\rVert_\infty$ for an exact anti-differencing in \eqref{eq:anti_difference_sufficient} grows at least linearly with signal length $L$.
Table~\ref{table:ls_error_bound} illustrates the case $N=2$, which shows the high error tolerance and its asymptotically linear growth with $L$.
Furthermore, for a fixed signal length, we observe that increasing $N$ generally reduces the admissible $\Vert \mathbf{e}_{z,a}\Vert_\infty$, as more polynomial coefficients are jointly estimated.

\begin{table}[htbp]
\centering
\caption{Error Tolerance of LS-based Anti-differencing \\for Recovering $z[k]$ from $(\Delta^2z)[k]$}
\renewcommand{\arraystretch}{1.25}
\begin{tabular}{ccc}
\toprule
\makecell{Signal Length $L$} & 
$\Vert\mathbf{B}^\dagger_{1,:}\Vert_1$ & 
\makecell{Admissible \\ $\Vert\mathbf{e}_{z,a}\Vert_\infty/\lambda$} \\
\midrule
32   & 9.38$\times 10^{-2}$ & 10.7 \\
128  & 2.34$\times 10^{-2}$ & 42.7 \\
512  & 0.59$\times 10^{-2}$ & 170.7 \\
\bottomrule
\end{tabular}
\label{table:ls_error_bound}
\end{table}

\section{Numerical Experiments}
In this section, we present the simulation results of our proposed framework.
All algorithms are implemented in Python.

\textbf{Evaluation Metrics:}
Two metrics are used to evaluate the recovery accuracy.
The first metric is the reconstruction signal-to-noise ratio ($\mathrm{SNR_r}$), which is defined as
\begin{equation}
    \mathrm{SNR_r} \triangleq 10\log_{10}\frac{\sum_k\gamma[k]^2}{\sum_k(\gamma[k]-\tilde{\gamma}[k])^2}.
\end{equation}
The second metric is the exact residue recovery rate ($\mathrm{R_{e}}$), defined as the fraction of test signals for which the entire residue vector is correctly recovered, i.e.
\begin{equation}
\mathrm{R_{e}}\triangleq
\frac{1}{N_\mathrm{test}}\sum_{i=1}^{N_\mathrm{test}}\mathbb{I}\left(\tilde{\mathbf{z}}^{(i)}=\mathbf{z}^{(i)}\right),
\end{equation}
where $N_\mathrm{test}$ is the number of the test signals, $\mathbb{I}(\cdot)$ denotes the indicator function, $\tilde{\boldsymbol{z}}^{(i)}$ and
$\boldsymbol{z}^{(i)}$ denote the recovered and true residue vectors of the $i$th test signal, respectively.
The global offset $2\lambda\mathbb{Z}$ is compensated independently for each test signal.

\textbf{Training Signal Generation:} For training set, each signal is generated as a zero-mean $\tau$-periodic bandlimited signal
\begin{equation}
\gamma(t)=\sum_{m=-M}^M\hat{\gamma}_me^{jm\omega_0t},
\quad \omega_0=\frac{2\pi}{\tau},
\quad \hat{\gamma}_0=0,
\label{eq:signal_gen}
\end{equation}
where $\hat{\gamma}_{-m}=\hat{\gamma}^*_{m}$ ensures realness.
Both real and imaginary parts of $\hat{\gamma}_{m}$, for $m>0$, are randomly drawn from the Gaussian distribution $\mathcal{N}(0,1)$.
Each signal is uniformly sampled at $t=kT_s$ over time period $[0, \tau)$, yielding a training sequence $\gamma[k]$ of length $L$.
Consequently, specifying an oversampling factor $\mathrm{OF}\in\mathbb{Z}^+$ leads to $M=\left\lfloor{L}/({2\mathrm{OF}})\right\rfloor$, where $M$ denotes the maximum frequency index, corresponding to the highest frequency $\omega_m=M\omega_0$. 

Unless otherwise specified, each model is trained on 15,000 signals of length $L=1024$, and both training and test signals are randomly generated following \eqref{eq:signal_gen}.
Each signal is scaled to achieve the prescribed folding rate $\rho$, such that $\Vert\boldsymbol\gamma[k]\Vert_\infty=\rho\lambda$.
The neural estimator is trained for 120 epochs using the Adam optimizer with an initial learning rate of $2\times10^{-3}$ and a batch size of 64, with the learning rate gradually reduced via cosine annealing.
Circular padding is used in the neural estimator to account for the periodicity of the training signals.

In the simulations, bandlimited projection is implemented by truncating the DFT coefficients outside the known signal bandwidth.
Moreover, additive white Gaussian noise (AWGN) is added to the ideal modulo samples before quantization.
The modulo SNR is defined as
\begin{equation}
\mathrm{SNR_{mod}}
\triangleq 10\log_{10}
\frac{\sum_ky[k]^2}{L\sigma_{\eta_a}^2},
\end{equation}
where $y[k]$ denotes the ideal modulo sample, $L$ is the signal length, and $\sigma_{\eta_a}^2$ is the variance of the AWGN.

\subsection{Comparison with Existing Recovery Algorithms}
We compare our recovery framework with LASSO-$\mathrm{B^2R^2}$ \cite{lasso_b2r2}, RSoD \cite{rsod} and MUNet \cite{munet}, which are computationally cheap and representative algorithms of three distinct recovery strategies: residue estimation using out-of-band frequency components, difference-based recovery in the time domain, and purely learning-based recovery, respectively.
To this end, the average reconstruction SNR ($\mathrm{SNR_r}$) under different folding rates ($\rho = 2,4,\ldots, 16$) and oversampling factors (OF $=2,3,\ldots,12$) is evaluated.

 \begin{figure*}[!t]
    \centering
    \includegraphics[width=0.96\textwidth]{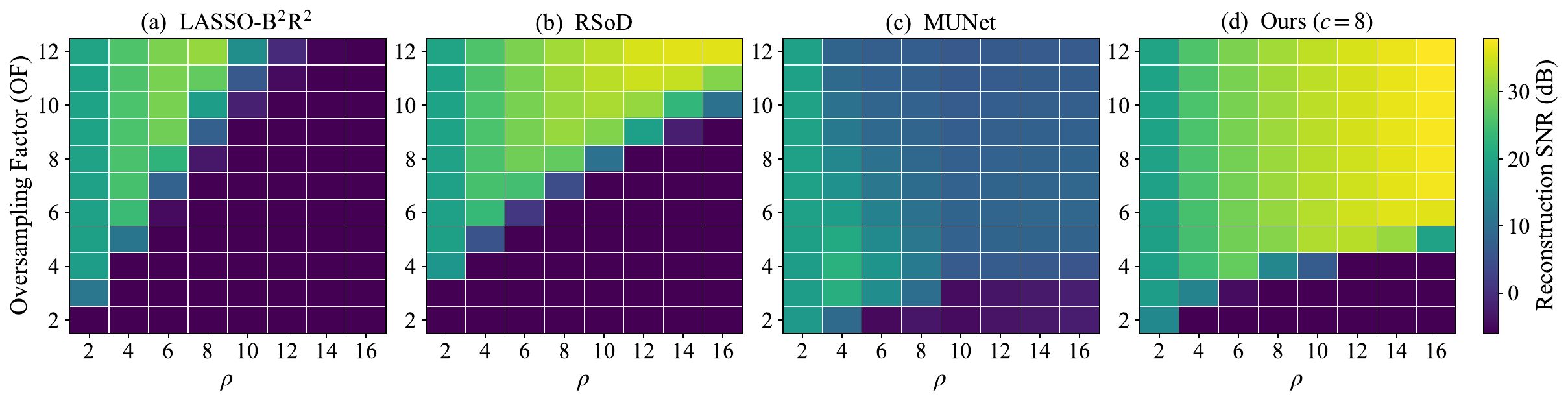}
    \vspace{-3mm}\caption{Reconstruction SNR ($\mathrm{SNR_r}$) of LASSO-$\mathrm{B^2R^2}$ \cite{lasso_b2r2}, RSoD \cite{rsod}, MUNet \cite{munet} and the proposed algorithm.
    Each configuration of oversampling factor (OF) and folding rate ($\rho$) is evaluated on 1,000 independent signals under AWGN with modulo SNR = 19.4~dB, followed by 4-bit quantization.
    The proposed recovery framework uses 3 neural estimators, trained separately for low ($\rho\in\{2,4\}$), moderate  ($\rho\in\{6,8\}$), and high  ($\rho\in\{10,12,14,16\}$) folding rates.
    The $\mathrm{SNR_r}$ of the neural estimates before correction and the exact residue recovery rate ($\mathrm{R_e}$) after correction for each configuration are shown in Fig. \ref{fig:sota_supp}.}
    \label{fig:sota_compare}
\end{figure*}

Each ($\rho$, OF) configuration is evaluated using 1,000 independently generated test signals.
To emulate noise introduced by practical modulo folding hardware \cite{6k+4, rsod}, modulo samples are corrupted by AWGN such that $\mathrm{SNR_{mod}}=19.4$~dB.
The noisy modulo samples are then quantized using 4 bits.

We train three models to cover low, moderate and high folding rates $\rho$ separately in this simulation.
The training setup for each model is listed in TABLE~\ref{table:training}.
All models adopt the architecture in TABLE~\ref{tab:nn_architecture} with a base channel width of $c=8$ (approx. 38K trainable parameters) and are trained on unquantized  modulo samples corrupted by AWGN, with $\mathrm{SNR}_\mathrm{mod}$ randomly ranging from 15 to 20 dB.
For a fair comparison, MUNet is trained under the same conditions specified in Table~\ref{table:training}.
\begin{table}[htbp]
\centering
\caption{Training Configurations OF three Neural Estimators\\ in Simulation A}
\renewcommand{\arraystretch}{1.4}
\begin{tabular}{cccc}
\toprule
Model & $\rho$ & [$\mathrm{OF_{min}},\mathrm{OF_{max}}$] & $\lambda$ \\
\midrule
\#1       & \{2, 4\} & [2,6] & 1/4 \\
\#2 & \{6,8\} & [3,7] & 1/8 \\
\#3    & \{10,12,14,16\} & [4,8] & 1/16 \\
\bottomrule
\end{tabular}
\label{table:training}
\end{table}

The results are presented in Fig. \ref{fig:sota_compare}.
LASSO-$\mathrm{B^2R^2}$ shows an abrupt phase-transition, which is consistent with its assumption on the sparsity of $\Delta z$, since the sparsity generally becomes weaker when $\rho$ increases.
RSoD has a better phase-transition, but is still limited by the sampling condition to ensure $(\Delta^N \gamma)[k] = \mathscr{M}_\lambda \left((\Delta^N y)[k]\right)$ (Eq. (8), \cite{rsod}), which is guaranteed under the sufficient condition \eqref{eq:rsod_suff_bound}.
End-to-end residue estimation using MUNet (approx. 2.4M parameters) achieves moderate recovery accuracy in some regimes where LASSO-$\mathrm{B^2R^2}$ and RSoD fail, but shows limited improvement with increasing OF, particularly at high folding rates.

\begin{figure}[htbp]
    \centering
    \includegraphics[width=0.5\textwidth]{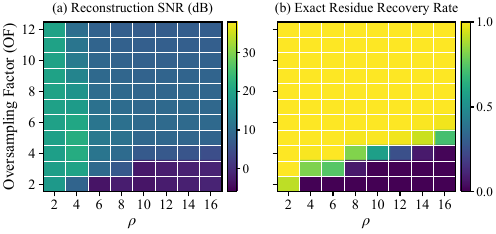}
    \vspace{-7.5mm}\caption{Supplementary results for Fig.~\ref{fig:sota_compare}(d).
    (a) $\mathrm{SNR_r}$ of three neural estimators (i.e., Model \#1, \#2 and \#3 in TABLE~\ref{table:training}) without correction.
    (b) Exact residue recovery rate ($\mathrm{R_e}$) after correction using PDDC with $N=2$ and LS-based anti-differencing. }
    \label{fig:sota_supp}
\end{figure}

Compared with the baseline methods, the proposed framework achieves substantially higher $\mathrm{SNR_r}$ at lower OFs, particularly under high folding rates, as shown in Fig.~\ref{fig:sota_compare}(d).
Fig.~\ref{fig:sota_supp} further illustrates the recovery performance of the proposed framework across different OFs and folding rates, before and after correction.
Similar to MUNet, Fig.~\ref{fig:sota_supp}(a) shows that neural estimators with far fewer parameters can also break through the sharp $\mathrm{SNR_r}$ phase-transition boundaries of LASSO-$\mathrm{B^2R^2}$ and RSoD by providing relatively coarse residue estimates without correction.
In particular, Model \#1 can generate good estimations without correction at low folding rates ($\rho$ = 2 or 4) especially for OF values seen during training.
The subsequent correction step (second-order PDDC + LS-based anti-differencing) then remarkably enlarges the high-$\mathrm{SNR_r}$ regions compared to LASSO-$\mathrm{B^2R^2}$ and RSoD by refining the neural estimates (Fig.~\ref{fig:sota_compare} (d)).
The exact residue recovery rate ($\mathrm{R_e}$) of each ($\rho$, OF) pair is shown in Fig.~\ref{fig:sota_supp}(b).

TABLE~\ref{table:sota_comp_time} reports the average runtime per signal at $\rho=8$ and $\mathrm{OF}=12$.
All algorithms are tested on an Intel Core i9-13980HX CPU.
MUNet and the proposed algorithm are additionally tested on an NVIDIA RTX 4080 Laptop GPU with batch sizes
$B=1$ and $B=128$.
The data loading time is excluded.
As shown in Table~\ref{table:sota_comp_time}, neural estimation dominates the overall runtime in the proposed algorithm.
Moreover, the proposed algorithm is approximately 6.6 times faster than MUNet on the CPU and 14 times faster on the GPU with $B=128$.
Although LASSO-$\mathrm{B^2R^2}$ and RSoD are faster on the CPU, the proposed algorithm achieves reliable recovery over a broader range of folding rates and oversampling factors while maintaining millisecond-level runtime.

\begin{table}[t]
\centering
\caption{Average runtime (ms) per signal of length $L=1024$ at $\rho=8$ and $\mathrm{OF}=12$.
The correction comprises PDDC and LS-based anti-differencing.}
\label{table:sota_comp_time}
\renewcommand{\arraystretch}{1.22}
\setlength{\tabcolsep}{4.1pt}
\begin{tabular}{ccccccc}
\toprule
\multirow{2}{*}{Platform}
& \multirow{2}{*}{\makecell{LASSO-\\$\mathrm{B^2R^2}$}}
& \multirow{2}{*}{RSoD}
& \multirow{2}{*}{MUNet}
& \multicolumn{3}{c}{Ours ($c=8$)} \\
\cmidrule(lr){5-7}
& & & & NN & Correction & \textbf{Total} \\
\midrule
CPU ($B=1$)
& 1.81 & \textbf{0.06} & 22.46 & 3.29 & 0.12 & \textbf{3.42} \\
GPU ($B=1$)
& -- & -- & \textbf{2.64} & 2.58 & 1.18 & \textbf{3.76} \\
GPU ($B=128$)
& -- & -- & 0.42 & 0.02 & 0.01 & \textbf{0.03} \\
\bottomrule
\end{tabular}
\end{table}

\subsection{Noise Robustness and Estimator Complexity}
In this section, we evaluate the proposed recovery framework across various $\mathrm{SNR_{mod}}$ levels at a high folding rate of $\rho=16$, providing a challenging setting to assess its robustness against noise.
Additionally, we investigate the impact of the neural estimator size on the exact residue recovery rate ($\mathrm{R_e}$) after correction.
To this end, we adopt the architecture in Table~\ref{tab:nn_architecture} with base channel widths $c\in\{2,4,32\}$.
Each model is trained with $\rho=16$, while OF is uniformly selected from $\{5,6,7,8\}$ and $\mathrm{SNR_{mod}}$ is uniformly sampled between $[12.5, 20.5]$ dB for each training signal.
The difference order of PDDC is set to $N=1$, $2$, and $3$ for $\mathrm{SNR}_{\mathrm{mod}}$ values of $\{10,15\}$, $20$, and $\{25,30\}$ dB, respectively.
This choice empirically balances the suppression of bandlimited estimation errors against noise amplification by finite differencing.
Each configuration of (OF, $\mathrm{SNR_{mod}}$) is then evaluated on 1,000 signals with OF $\in\{5,6,\ldots,10\}$ and $\mathrm{SNR_{mod}}\in\{10,15,20,25,30\}$ dB.

\begin{figure}[htbp]
    \centering
    \includegraphics[width=0.495\textwidth]{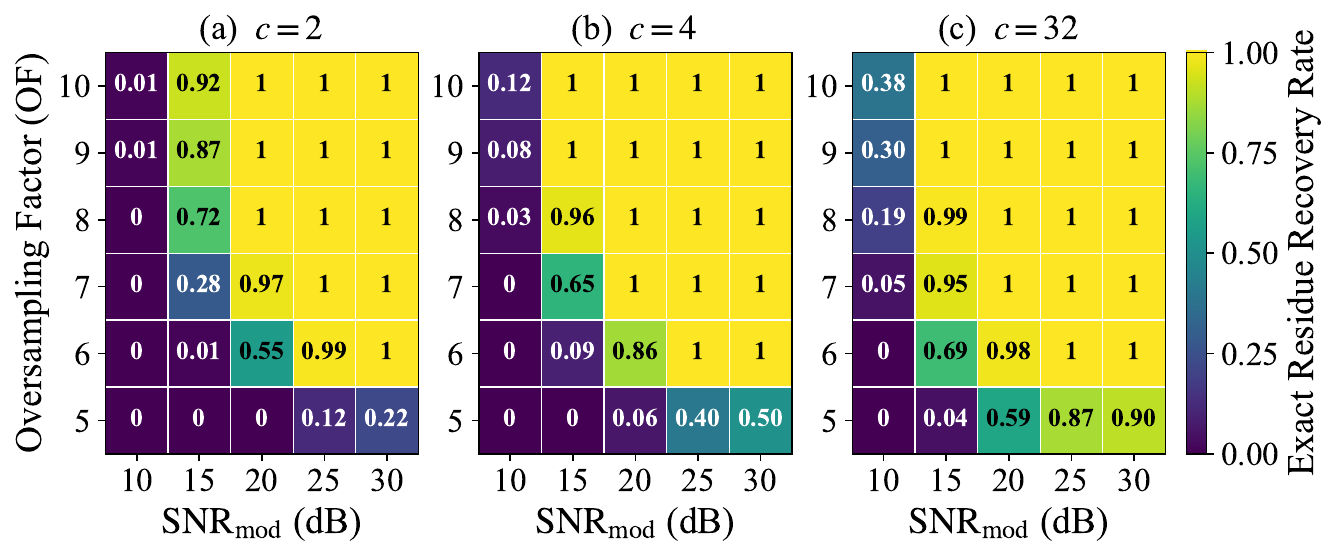}
    \vspace{-3mm}\caption{Exact residue recovery rates ($\mathrm{R_{e}}$) achieved by three neural estimators followed by correction under different oversampling factors (OF) and  $\mathrm{SNR}_{\mathrm{mod}}$ levels without quantization.
    The folding rate is fixed at $\rho=16$.
    All three estimators adopt the architecture in Table~\ref{tab:nn_architecture} but with different base channel widths: (a) $c=2$ (approx. 2.7K parameters), (b) $c=4$ (approx. 9.8K parameters), (c) $c=32$ (approx. 0.6M parameters).
    Each configuration of OF and $\mathrm{SNR_{mod}}$ is evaluated on 1,000 independent signals.}
    \label{fig:noise_heatmap}
\end{figure}

Fig.~\ref{fig:noise_heatmap} reveals that increasing the estimator size primarily expands the success region of the proposed framework.
Even the neural estimator with only 2.7K parameters achieves a 100\% exact residue recovery rate for all evaluated configurations with $\mathrm{SNR_{mod}}\geq20$ dB and $\mathrm{OF}\geq8$.
The benefit of a larger estimator becomes noticeable near the recovery boundary, particularly at low OFs, where the $c=32$ estimator more frequently provides correctable estimates.
Under severe noise ($\mathrm{SNR_{mod}}=10$ dB), the performance of all estimators deteriorates substantially.
This is because residue estimation becomes intrinsically more challenging under high noise, and the success region of PDDC shrinks meanwhile as the noise level increases.
These results illustrate the tradeoff between model size and robustness under challenging scenarios.

\begin{figure}[htbp]
    \centering
    \includegraphics[width=0.49\textwidth]{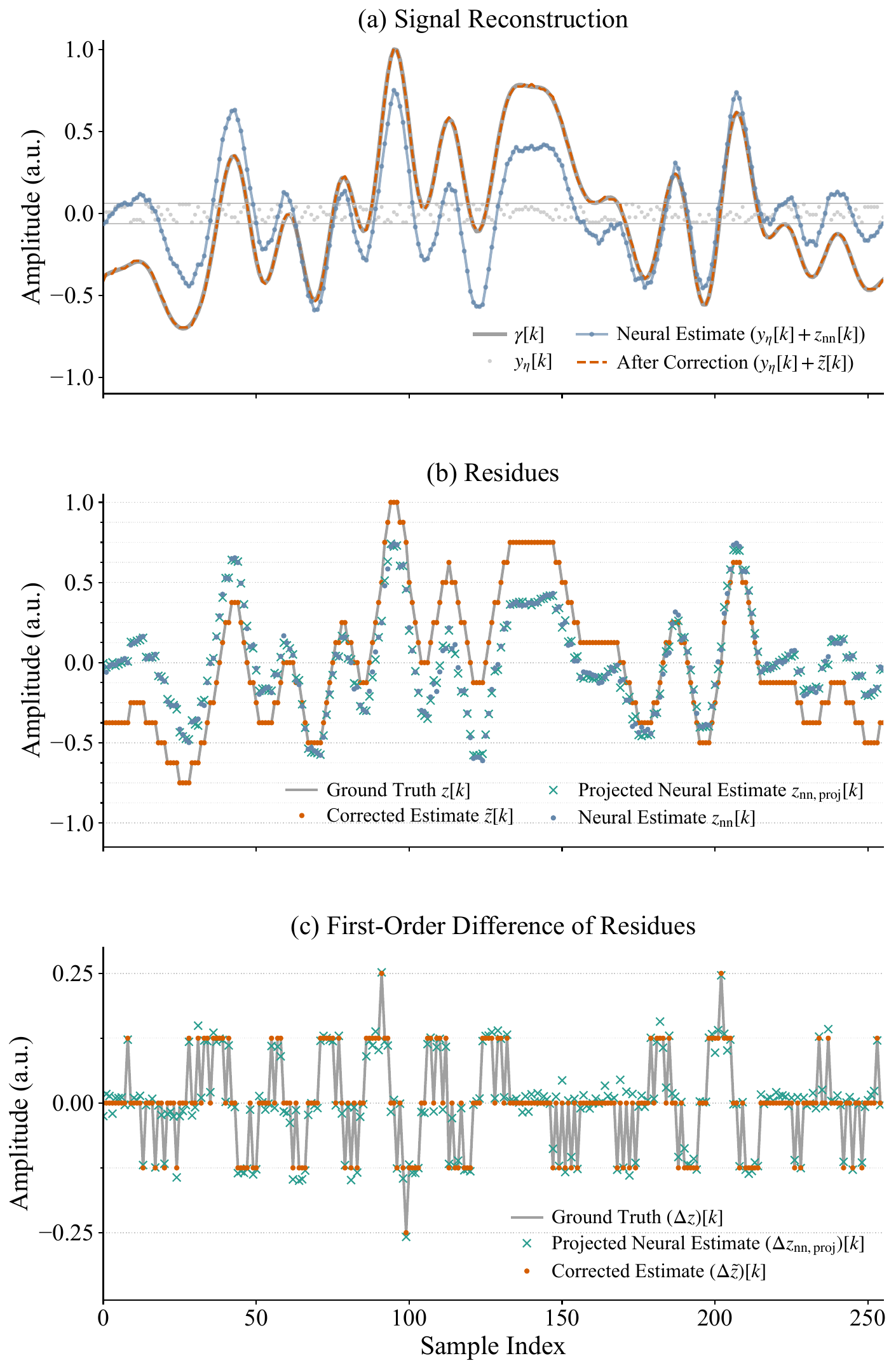}
    \vspace{-3mm}\caption{Example of the proposed recovery algorithm at $\rho=16$, $\mathrm{OF}=8$, and $\mathrm{SNR}_{\mathrm{mod}}=15$ dB with 3-bit quantization.
    (a) Signal reconstruction from noisy modulo samples $y_\eta[k]$.
    (b) The proposed scheme corrects the erroneous neural residue estimate.
    (c) Although the projected neural estimate is inaccurate, rounding its first-order difference to $2\lambda\mathbb{Z}$ exactly recovers the true residue difference.}
    \label{fig:recovery_example}
\end{figure}

Fig.~\ref{fig:recovery_example} presents an example of recovering a bandlimited signal of length 256 using the above neural estimator with $c=4$ (Fig.~\ref{fig:noise_heatmap}) under $\rho=16$, OF = 8, $\mathrm{SNR_{mod}}=15$ dB and 3-bit quantization, without retraining.
PDDC with $N = 1$ is applied.
The proposed recovery algorithm produces a high-SNR recovery (34.6 dB) after correction, although the neural network only generates a coarse estimation that deviates quite largely from the ground truth (Fig. \ref{fig:recovery_example}(a)).
While the neural estimator yields a bandlimited-like signal, its residues after bandlimited projection however does not fall on $2\lambda\mathbb{Z}$ (Fig. \ref{fig:recovery_example}(b)).
The first-order difference operation suppresses the bounded bandlimited error while preserving the folding transitions, leading to the exact correction after applying $\operatorname{Round_{2\lambda}}(\cdot)$ (Fig. \ref{fig:recovery_example}(c)).

\subsection{Compatibility of PDDC with Existing Algorithms}
PDDC can be applied to any residue estimator whose projected estimation error satisfies the sufficient condition in \eqref{eq:suff_e}.
This section compares the proposed neural estimator with existing methods (LASSO-$\mathrm{B^2R^2}$ \cite{lasso_b2r2}, RSoD \cite{rsod}, FP-Alg \cite{fp_alg}, ITER-SIS \cite{iter_sis}) as potential initializers for PDDC.
Using the trained neural estimators and test signals from Simulation A, we evaluate the empirical cumulative distribution functions (CDFs) of the normalized estimation errors in the difference domain at three representative folding rates $\rho=4, 8, 16$.

 \begin{figure*}[t]
    \centering
    \includegraphics[width=0.85\textwidth]{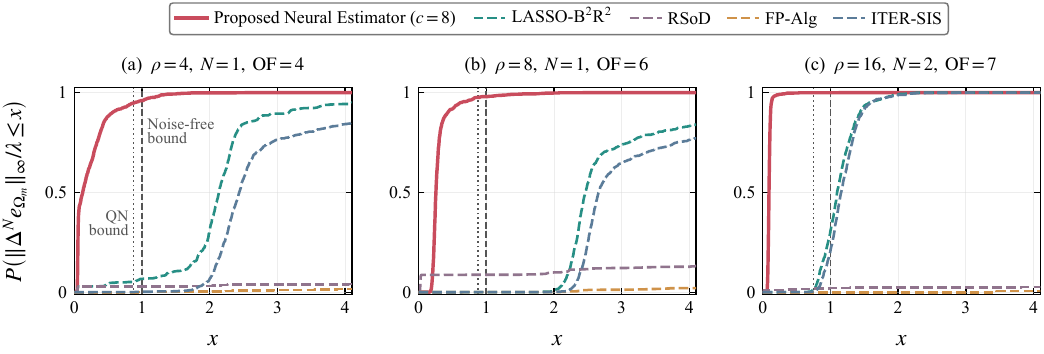}
    \vspace{-2mm}\caption{Empirical CDFs of normalized error in the difference domain obtained by different algorithms prior to PDDC.
    The CDF value evaluated at a correction bound represents the percentage of test signals satisfying the corresponding sufficient condition for exact correction of $\Delta^Nz$ by PDDC. 
    Therefore, a curve concentrated further to the top left indicates a larger correctable proportion. Each configuration of ($\rho$, $N$ and OF) is evaluated on 1,000 independent signals, with modulo SNR = 19.4~dB and 4-bit quantization.
    Note that the actual sufficient bound for correcting $\Delta^Nz$ is smaller than the quantization-noise (QN) bound due to additional AWGN.}
    \label{fig:cdf_delta_error}
\end{figure*}

The results are shown in Fig. \ref{fig:cdf_delta_error}.
In the noiseless case, exact correction is guaranteed when $\Vert\Delta^N e_{\Omega_m}\Vert_\infty/\lambda<1$.
The noise-free bounds are marked in dashed lines.
Measurement noise in modulo samples reduces the admissible error bound, shifting the threshold to the left.
The sufficient bounds accounting for 4-bit quantization, which can be calculated by $1-2^{N-4}$, are marked in dotted lines.
The proportion of errors below this threshold therefore measures how frequently the corresponding sufficient condition is satisfied.
Note that additional AWGN further reduces the correction margin.
TABLE~\ref{table:ecdf} further validates the effectiveness of PDDC and the subsequent LS-based anti-differencing in the proposed algorithm.

The neural estimators yield significantly smaller difference-domain errors than other evaluated methods.
Their empirical CDFs approach 1 before the quantization-noise bound in all three configurations, with particularly small errors at $\rho=16$ due to $N=2$.
These results illustrate the better suitability of neural estimators for the subsequent PDDC.

\begin{table}[htbp]
\centering
\caption{Verification of the proposed correction scheme. $\mathrm{R_{e,\Delta}}$ denotes the exact residue recovery rate in the difference domain.}
\label{table:ecdf}
\renewcommand{\arraystretch}{1.35}
\setlength{\tabcolsep}{5.2pt}
\begin{tabular}{ccccc}
\toprule
\makecell{Config. in \\ Fig.~\ref{fig:cdf_delta_error}}  &
\makecell{ECDF at\\ QN Bound} &
\makecell{$\mathrm{R_{e,\Delta}}$} &
\makecell{$\mathrm{R_e}$} &
\makecell{$\mathrm{SNR_r}$ (dB)} \\
\midrule
(a)   & 0.948 & 0.942 & 0.942 & 23.78 \\
(b)  & 0.975 & 0.96 & 0.96 & 30.51 \\
(c)          & 1 & 1 & 1 & 37.52 \\
\bottomrule
\end{tabular}
\end{table}

\subsection{Generalization Across Signal Models and Configurations}
In this section, we evaluate the generalization capability of the proposed recovery algorithm across signal configurations that are unseen during the training of neural estimator.
The same lightweight neural estimator with $c=4$, evaluated in Fig.~\ref{fig:noise_heatmap}(b), is used throughout the evaluation without retraining.
Note that the model is trained on the signals generated according to \eqref{eq:signal_gen} at $\rho=16$.
The evaluation considers the following signal classes. 

\subsubsection{Configuration-Mismatch Signals}
The test signals follow the generation model in \eqref{eq:signal_gen} but have different signal lengths $L$ and folding rates $\rho$ from training signals.

\subsubsection{Sum of Sines (SoS)}
Each SoS signal is generated as the sum of five sinusoids:
\begin{equation}
\gamma(t)=\sum_{i=1}^{5} a_i
\sin\left(2\pi f_i t+\phi_i\right),    
\end{equation}
 where amplitudes $a_i$ and phases $\phi_i$ are drawn uniformly from $\mathcal{U}[0.1,1]$ and
$\mathcal{U}[0,2\pi]$, respectively.
The signal has the maximum frequency $f_\mathrm{max}=0.5$ Hz of duration 100 seconds.
To ensure the periodicity over the observation interval, the frequencies $f_i$ are randomly selected from $\{0.01,0.02,...,0.5\}$ Hz.
The signals are sampled at $f_s=2\mathrm{OF}f_\mathrm{max}$.

\subsubsection{Sinc Mixtures}
Each signal is generated as the linear combination of ten shifted sinc signals:
\begin{equation}
\gamma(t)=\sum_{i=1}^{10} a_i
\operatorname{sinc}\!\left(2f_{\max}(t-\tau_i)\right),
\end{equation}
where the amplitudes $a_i$ are drawn uniformly from
$\mathcal{U}[-1,1]$, and the centers $\tau_i$ are uniformly spaced over
$[-20,20]$ s.
The signals are observed over $[-25,25]$ s, and are sampled at $f_s=2\mathrm{OF}f_\mathrm{max}$.
The test signals are therefore neither necessarily zero-mean, nor strictly periodic on the observation interval.

\begin{figure}[htbp]
    \centering
    \includegraphics[width=0.38\textwidth]{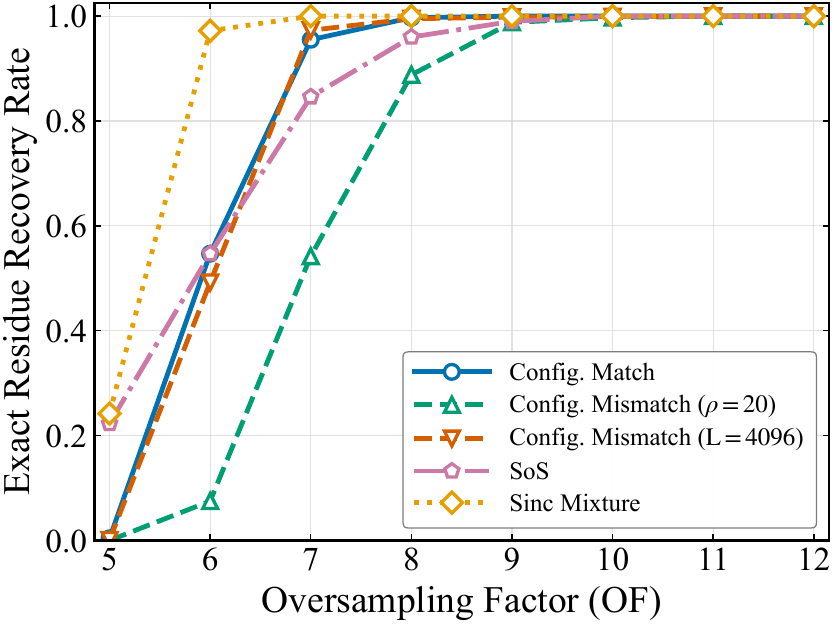}
    \vspace{-1mm}\caption{Generalization performance of the proposed recovery framework using the same neural estimator ($c=4$, with approx. 9.8K parameters) reported in Fig. \ref{fig:noise_heatmap}(b) without retraining.
    The exact residue recovery rate ($\mathrm{R_e}$) is evaluated under test conditions different from the one used during training.
    The modulo samples have $\mathrm{SNR_{mod}}=20$ dB and are subsequently quantized using 3 bits.
    Each configuration is evaluated on 1,000 independent signals.}
    \label{fig:ood_generalize}
\end{figure}

The average $\mathrm{SNR_{mod}}$ of all three classes of test signals is set to 20 dB under AWGN, and is followed by a 3-bit quantizer.
Each configuration is evaluated on 1,000 independently generated signals, each scaled to match the prescribed folding rate $\rho=16$.
In the mismatch test on folding rate, the signals are instead scaled to $\rho=20$.
We use second-order PDDC for this moderate noise case.
The exact residue recovery rates $\mathrm{R_e}$ of different signals are presented in Fig.~\ref{fig:ood_generalize}, which shows the good generalization ability of the proposed recovery framework using the lightweight neural estimator across all three signal classes without retraining.

 For the configuration-mismatch signals, changing the length from $L=1024$ to $4096$ hardly impacts the recovery accuracy, whereas increasing the folding rate from $\rho=16$ to $20$ requires higher oversampling for robust recovery.
 Nevertheless, the exact recovery rate remains close to 1 at $\mathrm{OF}\geq9$ for $\rho=20$.
 For sinc mixture signals, near-perfect recovery is achieved from $\mathrm{OF}=7$. 
 SoS signals are more challenging, which is likely due to the sparsity in spectrum, but still reach an exact residue recovery rate above $0.95$ from $\mathrm{OF}=8$.
 For all evaluated signal configurations, the exact recovery rate approaches 1 at $\mathrm{OF}\geq9$, while the training-matched configuration achieves perfect recovery at $\mathrm{OF}\geq8$.
 These results demonstrate the same lightweight neural estimator can assist robust recovery across variations in signal length, folding rate and signal model without retraining.

\subsection{Short Block and High Folding Rate}
The simulation in this section has two aims.
First,  we evaluate the proposed recovery algorithm using a neural estimator with $c=4$ under severe folding.
In addition, we test on short blocks that do not fulfill the sufficient condition to apply the $\kappa_n$-based anti-differencing \cite{rsod}.
Processing short blocks is particularly important when low-latency processing is desired.

\begin{figure}[htbp]
    \centering
    \includegraphics[width=0.405\textwidth]{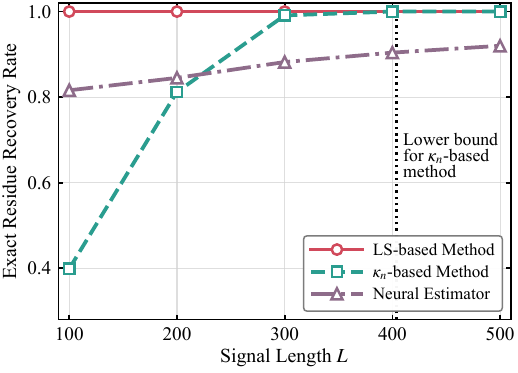}
    \vspace{-3mm}\caption{Comparison among NN-based, $\kappa_n$-based \cite{rsod}, and the proposed LS-based anti-difference algorithms for short signal blocks at folding rate $\rho=100$, nominal OF $=17$, $\mathrm{SNR_{mod}}=20$~dB and 4-bit quantization.
    The vertical dotted line is the sufficient bound on the signal length for guaranteed recovery using the $\kappa_n$-based method.
    $(\Delta^2z)[k]\in 2\lambda\mathbb{Z}$ are correctly recovered by a retrained neural estimator with base channel width $c=4$ and PDDC with $N=2$ before anti-differencing.
    Exact residue recovery rate ($\mathrm{R_e}$) for each signal length is evaluated on 1,000 independent trials.
    }
    \label{fig:short_block}
\end{figure}

As stress tests, we choose a high folding rate $\rho=100$, for which the $\kappa_n$-based anti-difference algorithm requires at least $J=\lceil 4(\rho+1)\rceil=404$ samples to guarantee its recovery \cite[Appendix B]{rsod}.
The neural estimator in Fig.~\ref{fig:noise_heatmap}(b) with $c=4$ and approx. 9.8K parameters is retrained for this simulation.
To contain enough training samples of all possible residues, the training set has 30,000 signals of length 512, with $\rho=100$, $\mathrm{SNR_{mod}}$ uniformly sampled between $[15, 20]$ dB and $\mathrm{OF}$ uniformly selected from 14 to 18.
For testing, we fix $\mathrm{OF}=17$, $\mathrm{SNR_{mod}}=20$ dB, 4-bit quantization and second-order PDDC.
Each signal length $L\in\{100,200,300,400,500\}$ is evaluated on 1,000 independent trials.
Due to the integer-valued frequency index $M$ in \eqref{eq:signal_gen}, the actual OF can be larger than 17.
The results are shown in Fig.~\ref{fig:short_block}.

Under this stressful configuration, the proposed recovery framework still produces 100\% accuracy for $z[k]$ estimation across all test lengths, if it is equipped with the proposed LS-based anti-difference algorithm.
Note that this also indicates that $(\Delta^2z)[k]$ are all exactly recovered by the neural estimator and PDDC.
In comparison, the $\kappa_n$-based algorithm yields reliable recovery when the minimum signal length requirement is satisfied, but degrades on shorter signal blocks.
Directly estimating the boundary values from the first $N$ neural estimates provides a simpler alternative, the recovery is however not guaranteed even when the test length approaches the training length.
These results highlight the benefit of jointly estimating the boundary values from the entire block using the LS-based method.

\begin{figure}[htbp]
    \centering
    \includegraphics[width=0.42\textwidth]{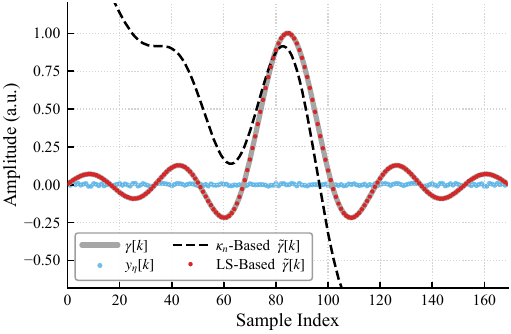}
    \vspace{-3mm}\caption{Comparison of the $\kappa_n$-based and LS-based anti-difference algorithms for modulo recovery of a sinc signal within the proposed recovery framework.
    Simulation setting: $\rho=100$, $\mathrm{OF}=17$, $\mathrm{SNR_{mod}}=20$~dB, and 4-bit quantization.
    The same neural estimator ($c=4$) used in Fig.~\ref{fig:short_block} is employed without retraining, followed by second-order PDDC.}
    \label{fig:LS_anti_diff}
\end{figure}

Fig.~\ref{fig:LS_anti_diff} further illustrates the recovery of a sinc signal under the test configuration without retraining the neural estimator.
The LS-based anti-differencing yields a successful recovery, whereas the $\kappa_n$-based method fails due to the insufficient block length.

\section{Conclusion and Future Work}
In this work, we presented a hybrid framework for recovering a bandlimited signal from its noisy modulo samples.
The central insight is that a lightweight neural estimator only needs to provide a correctable initialization, while a subsequent deterministic correction (i.e., PDDC + LS-based anti-differencing) exploits the signal structure and modulo lattices to recover the residues under an explicit condition.
Therefore, the proposed recovery algorithm shares the advantage of neural networks, i.e., providing coarse estimates for challenging inverse problems, but meanwhile includes the advantage of the classic higher-order difference method that renders the recovery guarantee interpretable.
Numerical experiments demonstrate the proposed algorithm improves the recovery at low oversampling factors compared with the evaluated baseline algorithms, while remaining computationally cheap.
Moreover, extensive simulations show that a single lightweight estimator robustly assists the recovery across various configurations without retraining. 

In future work, the proposed recovery scheme can be validated on real hardware data.
Additionally, a more interpretable and non-learning-based estimator can be investigated.
Furthermore, for input signals with high bandwidth, modulo samples may suffer from undesired artifacts induced by practical modulo circuits, such as impulsive distortions \cite{rsod, fpga, microcontroller1}.
Therefore, alongside improvements in hardware design, exploring estimators robust to these impairments is also part of the future work.

\appendix
\subsection{Proof of Corollary 1}
To analyze the asymptotic scaling property of the error tolerance with respect to the signal length $L$ under a fixed difference order N, we first factorize the binomial basis matrix as $\mathbf B=\mathbf X\mathbf D$ to separate its column-dependent growth rate w.r.t $L$, where
\begin{equation}
    \mathbf D \triangleq \operatorname{diag}\left(1,\frac{L}{1!},\ldots, \frac{L^{N-1}}{(N-1)!} \right)
\end{equation}
is a diagonal matrix, and $\mathbf X\in\mathbb R^{L\times N}$ with
\begin{equation}
    \mathbf X_{k,m} \triangleq \frac{m!}{L^m}\binom{k}{m}.
\end{equation}
Plug in the binomial in \eqref{eq:binomial_def}, we have
\begin{align}
    \mathbf X_{k,m}
    &=\prod_{i=0}^{m-1}\left(\frac{k}{L}-\frac{i}{L}\right)\nonumber\\
    &=\left(\frac{k}{L}\right)^m+\sum_{j=1}^m\left(\frac{k}{L}\right)^{m-j}\frac{\xi_j}{L^j},
\end{align}
where $\xi_j$ are coefficients independent of $L$. 
Since $0\leq k \leq L-1$, we have
\begin{align}
    \left|\mathbf X_{k,m}-\left(\frac{k}{L}\right)^m\right|
    &=\left| \sum_{j=1}^m\left(\frac{k}{L}\right)^{m-j}\frac{\xi_j}{L^j}\right| \nonumber \\
    &\leq\sum_{j=1}^{m}\left|\frac{\xi_j}{L^j}\right| 
    \leq \frac{1}{L}\sum_{j=1}^{m}\vert \xi_j \vert.
\end{align}
Therefore, 
\begin{align}
    \mathbf X_{k,m}=\left(\frac{k}{L}\right)^m+\mathcal{O}(L^{-1}).
\end{align}
Furthermore, since $0\leq k \leq L-1$ and $N\leq L$, it follows $\vert \frac{k-i}{L}\vert\leq1$, implying that each entry of $\mathbf X$ is $\mathcal{O}(1)$.
Next, we define the $N\times N$ Gram matrix w.r.t the columns of $\mathbf{X}$ as
$\mathbf{G} \triangleq \frac{1}{L}\mathbf{X}^\mathsf T\mathbf X$,
where 
\begin{align}
    \mathbf{G}_{m,n}
    &=\frac{1}{L}\sum_{k=0}^{L-1}\mathbf X_{k,m}\mathbf X_{k,n} \nonumber \\
    &= \frac{1}{L}\sum_{k=0}^{L-1}\left(\frac{k}{L}\right)^{m+n}+\mathcal{O}(L^{-1}),
\end{align}
For $L\longrightarrow \infty$, using Riemann sum, we have
\begin{align}
   \mathbf{G}_{m,n}
   &\longrightarrow \int_0^1x^{m+n}dx=\frac{1}{m+n+1}.
\end{align}
Since $m$ and $n$ are independent of $L$, and the limit of $\mathbf G$ for $L\longrightarrow \infty$ is invertible, each entry of $\mathbf G ^ {-1}$ is also $\mathcal{O}(1)$.
Then, establishing $\mathbf{B}^\dagger$ as
\begin{align}
    \mathbf B^\dagger
    = \left(\mathbf{B}^\mathsf T\mathbf{B}\right)^{-1}\mathbf{B}^\mathsf T
    =\mathbf D^{-1}(\mathbf X^{\mathsf T}\mathbf X)^{-1}\mathbf X^{\mathsf T}
    =\frac{1}{L}\mathbf D^{-1}\mathbf{G}^{-1}
    \mathbf X^{\mathsf T}.
\end{align}
allows us to write each entry of $\mathbf{B}^\dagger$ as
\begin{align}
    \mathbf B^\dagger_{j,k}
    = \frac{1}{L}\mathbf{D}^{-1}_{j,j}\left(\mathbf G^{-1}\mathbf X ^\mathsf T\right)_{j,k}
    = \frac{1}{L}\frac{j!}{L^j}\sum_{m=0}^{N-1}\mathbf{G}^{-1}_{j,m}\mathbf{X}_{k,m}.
\end{align}
Since $N$ is fixed and all entries of both $\mathbf{G}^{-1}$ and $\mathbf{X}$ have $\mathcal{O}(1)$, it follows that $\mathbf{B}^\dagger_{j,k}$ is $\mathcal{O}(L^{-j-1})$.
Consequently, we have
\begin{equation}
    \Vert\mathbf B^\dagger_{j,:}\Vert_1
    = \sum_{k=0}^{L-1}\vert\mathbf B^\dagger_{j,k}\vert
    =O(L^{-j}),
    \qquad j=1,\ldots,N-1.
\end{equation}

\bibliographystyle{IEEEtran}
\bibliography{refs}

@ARTICLE{us-alg,
  author={Bhandari, Ayush and Krahmer, Felix and Raskar, Ramesh},
  journal={IEEE Transactions on Signal Processing}, 
  title={On Unlimited Sampling and Reconstruction}, 
  year={2021},
  volume={69},
  number={},
  pages={3827-3839},
  doi={10.1109/TSP.2020.3041955}}

@INPROCEEDINGS{on_us,
  author={Bhandari, Ayush and Krahmer, Felix},
  booktitle={2019 13th International conference on Sampling Theory and Applications (SampTA)}, 
  title={On Identifiability in Unlimited Sampling}, 
  year={2019},
  volume={},
  number={},
  pages={1-4},
  doi={10.1109/SampTA45681.2019.9030894}}

@article{stable_us,
  title={Stability in unlimited sampling},
  author={Romero, Jos{\'e} Luis and Shafkulovska, Irina},
  journal={arXiv preprint arXiv:2603.24425},
  year={2026}
}

@ARTICLE{surprise_hysteresis,
  author={Florescu, Dorian and Krahmer, Felix and Bhandari, Ayush},
  journal={IEEE Transactions on Signal Processing}, 
  title={The Surprising Benefits of Hysteresis in Unlimited Sampling: Theory, Algorithms and Experiments}, 
  year={2022},
  volume={70},
  number={},
  pages={616-630},
  doi={10.1109/TSP.2022.3142507}}

@article{generalized_hysteresis,
  title={Generalized Modulo Hysteresis Encoding},
  author={Beckmann, Matthias and Jeschke, J{\"u}rgen},
  journal={arXiv preprint arXiv:2608.01270},
  year={2026}
}

@INPROCEEDINGS{local_average,
  author={Florescu, Dorian and Bhandari, Ayush},
  booktitle={ICASSP 2022 - 2022 IEEE International Conference on Acoustics, Speech and Signal Processing (ICASSP)}, 
  title={Unlimited Sampling with Local Averages}, 
  year={2022},
  volume={},
  number={},
  pages={5742-5746},
  doi={10.1109/ICASSP43922.2022.9747127}}

@ARTICLE{prediction_based,
  author={Romanov, Elad and Ordentlich, Or},
  journal={IEEE Signal Processing Letters}, 
  title={Above the Nyquist Rate, Modulo Folding Does Not Hurt}, 
  year={2019},
  volume={26},
  number={8},
  pages={1167-1171},
  doi={10.1109/LSP.2019.2923835}}

@INPROCEEDINGS{wavelet,
  author={Rudresh, Sunil and Adiga, Aniruddha and Shenoy, Basty Ajay and Seelamantula, Chandra Sekhar},
  booktitle={2018 IEEE International Conference on Acoustics, Speech and Signal Processing (ICASSP)}, 
  title={Wavelet-Based Reconstruction for Unlimited Sampling}, 
  year={2018},
  volume={},
  number={},
  pages={4584-4588},
  doi={10.1109/ICASSP.2018.8461466}}

@INPROCEEDINGS{iter_sis,
  author={Guo, Ruiming and Bhandari, Ayush},
  booktitle={ICASSP 2023 - 2023 IEEE International Conference on Acoustics, Speech and Signal Processing (ICASSP)}, 
  title={ITER-SIS: Robust Unlimited Sampling Via Iterative Signal Sieving}, 
  year={2023},
  volume={},
  number={},
  pages={1-5},
  doi={10.1109/ICASSP49357.2023.10094780}}

@article{msquid,
  title={mSQUID: Model-Based Learned Modulo Recovery at Low Sampling Rates},
  author={Kvich, Yhonatan and Arie, Rotem and Hasan, Hana and Shah, Shaik Basheeruddin and Eldar, Yonina C},
  journal={arXiv preprint arXiv:2510.18729},
  year={2025}
}

@misc{cofmo,
      title={Decoupled Coarse-to-Fine Learning for Modulo Signal Recovery}, 
      author={Yutao Jin and Wenyi Yan and Zichen Wang and Hongqing Liu and Guoquan Li and Lu Gan},
      year={2026},
      eprint={2611.39909},
      archivePrefix={arXiv},
      primaryClass={eess.SP},
      url={https://arxiv.org/abs/2611.39909}, 
}

@INPROCEEDINGS{munet,
  author={Koenen, Sem and Van De Schaft, Vincent and van Sloun, Ruud J. G.},
  booktitle={ICASSP 2025 - 2025 IEEE International Conference on Acoustics, Speech and Signal Processing (ICASSP)}, 
  title={Deep Learning for Modulo Sampling of FRI Signals}, 
  year={2025},
  volume={},
  number={},
  pages={1-5},
  doi={10.1109/ICASSP49660.2025.10890151}}

@INPROCEEDINGS{hod_fp,
  author={Guo, Ruiming and Bhandari, Ayush},
  booktitle={2025 IEEE 10th International Workshop on Computational Advances in Multi-Sensor Adaptive Processing (CAMSAP)}, 
  title={HoD-FP Algorithm for Unlimited Sensing: Where Time Meets Frequency}, 
  year={2025},
  volume={},
  number={},
  pages={116-120},
  doi={10.1109/CAMSAP66162.2025.11423992}}

@INPROCEEDINGS{hod_se,
  author={Guo, Ruiming and Pavlíček, Václav and Bhandari, Ayush},
  booktitle={ICASSP 2026 - 2026 IEEE International Conference on Acoustics, Speech and Signal Processing (ICASSP)}, 
  title={Enhancing Doppler and FMCW Radars via Unlimited Sensing}, 
  year={2026},
  volume={},
  number={},
  pages={761-765},
  doi={10.1109/ICASSP55912.2026.11461455}}

@ARTICLE{rsod,
  author={Yan, Wenyi and Li, Zeyuan and Gan, Lu and Liu, Hongqing and Li, Guoquan},
  journal={IEEE Transactions on Signal Processing}, 
  title={Difference-Based Recovery for Modulo Sampling: Tightened Bounds and Robustness Guarantees}, 
  year={2026},
  volume={74},
  number={},
  pages={2145-2158},
  doi={10.1109/TSP.2026.3696002}}

@ARTICLE{fp_alg,
  author={Bhandari, Ayush and Krahmer, Felix and Poskitt, Thomas},
  journal={IEEE Transactions on Signal Processing}, 
  title={Unlimited Sampling From Theory to Practice: Fourier-Prony Recovery and Prototype ADC}, 
  year={2022},
  volume={70},
  number={},
  pages={1131-1141},
  doi={10.1109/TSP.2021.3113497}}

@INPROCEEDINGS{b2r2,
  author={Azar, Eyar and Mulleti, Satish and Eldar, Yonina C.},
  booktitle={ICASSP 2022 - 2022 IEEE International Conference on Acoustics, Speech and Signal Processing (ICASSP)}, 
  title={Residual Recovery Algorithm for Modulo Sampling}, 
  year={2022},
  volume={},
  number={},
  pages={5722-5726},
  doi={10.1109/ICASSP43922.2022.9747881}}

@ARTICLE{stft_based,
  author={Bernardo, Neil Irwin},
  journal={IEEE Access}, 
  title={Short-Time Fourier Transform-Based Signal Recovery for Modulo Analog-to-Digital Converters}, 
  year={2026},
  volume={14},
  number={},
  pages={7308-7324},
  doi={10.1109/ACCESS.2026.3653404}}

@INPROCEEDINGS{lasso_b2r2,
  author={Shah, Shaik Basheeruddin and Mulleti, Satish and Eldar, Yonina C.},
  booktitle={ICASSP 2023 - 2023 IEEE International Conference on Acoustics, Speech and Signal Processing (ICASSP)}, 
  title={Lasso-Based Fast Residual Recovery For Modulo Sampling}, 
  year={2023},
  volume={},
  number={},
  pages={1-5},
  doi={10.1109/ICASSP49357.2023.10097222}}

@article{cs_based,
  title={Compressed sensing based residual recovery algorithms and hardware for modulo sampling},
  author={Shah, Shaik Basheeruddin and Mulleti, Satish and Eldar, Yonina C},
  journal={arXiv preprint arXiv:2412.12724},
  year={2024}
}

@ARTICLE{omp,
  author={Bernardo, Neil Irwin and Shah, Shaik Basheeruddin and Eldar, Yonina C.},
  journal={IEEE Transactions on Signal Processing}, 
  title={Modulo Sampling: Performance Guarantees in the Presence of Quantization}, 
  year={2025},
  volume={73},
  number={},
  pages={3829-3842},
  doi={10.1109/TSP.2025.3598420}}

@INPROCEEDINGS{radar1,
  author={Feuillen, Thomas and Alaee-Kerahroodi, Mohammad and Bhandari, Ayush and R, Bhavani Shankar M. and Ottersten, Björn},
  booktitle={2022 IEEE Radar Conference (RadarConf22)}, 
  title={Unlimited Sampling for FMCW Radars: A Proof of Concept}, 
  year={2022},
  volume={},
  number={},
  pages={1-5},

  doi={10.1109/RadarConf2248738.2022.9764291}}

@INPROCEEDINGS{fiber1,
  author={Liang, Zhiwei and Randel, Sebastian and Wahls, Sander},
  booktitle={2025 Optical Fiber Communications Conference and Exhibition (OFC)}, 
  title={Numerical Investigation of Modulo-Based Analog-to-Digital Conversion for PCS-64-QAM}, 
  year={2025},
  volume={},
  number={},
  pages={1-3},
  doi={}}

@INPROCEEDINGS{fiber2,
  author={Liang, Zhiwei and Randel, Sebastian and Wahls, Sander},
  booktitle={ICASSP 2026 - 2026 IEEE International Conference on Acoustics, Speech and Signal Processing (ICASSP)}, 
  title={Power Consumption of Modulo SAR ADCs: A Semi-Analytical Case Study}, 
  year={2026},
  volume={},
  number={},
  pages={781-785},
  doi={10.1109/ICASSP55912.2026.11464844}}

@ARTICLE{mimo,
  author={Liu, Ziang and Bhandari, Ayush and Clerckx, Bruno},
  journal={IEEE Transactions on Communications}, 
  title={$\lambda$–MIMO: Massive MIMO Via Modulo Sampling}, 
  year={2023},
  volume={71},
  number={11},
  pages={6301-6315},
  doi={10.1109/TCOMM.2023.3305528}}

@ARTICLE{audio,
  author={Guo, Ruiming and Zhu, Yuliang and Bhandari, Ayush},
  journal={IEEE Transactions on Audio, Speech and Language Processing}, 
  title={Re-thinking Digital Audio via Unlimited Sensing: Theory, Algorithms, and Hardware Validation}, 
  year={2026},
  volume={},
  number={},
  pages={1-16},
  doi={10.1109/TASLPRO.2026.3739166}}

@ARTICLE{fpga,
  author={Li, Zeyuan and Yan, Wenyi and Gan, Lu and Li, Guoquan and Liu, Hongqing},
  journal={IEEE Open Journal of Circuits and Systems}, 
  title={An FPGA-Calibrated Modulo ADC for High-Dynamic-Range Signal Acquisition}, 
  year={2026},
  volume={7},
  number={},
  pages={296-307},
  doi={10.1109/OJCAS.2026.3694303}}

@article{microcontroller1,
author = {Mulleti, Satish and Reznitskiy, Eliya and Savariego, Shlomi and Namer, Moshe and Glazer, Nimrod and Eldar, Yonina C.},
title = {A hardware prototype of wideband high-dynamic range analog-to-digital converter},
journal = {IET Circuits, Devices \& Systems},
volume = {17},
number = {4},
pages = {181-192},
doi = {https://doi.org/10.1049/cds2.12156},

year = {2023}
}

@ARTICLE{microcontroller2,
  author={Zhu, Jiang and Ma, Junnan and Liu, Zhenlong and Qu, Fengzhong and Zhu, Zheng and Zhang, Qi},
  journal={IEEE Transactions on Instrumentation and Measurement}, 
  title={A Modulo Sampling Hardware Prototype and Reconstruction Algorithms Evaluation}, 
  year={2025},
  volume={74},
  number={},
  pages={1-11},
  doi={10.1109/TIM.2025.3551491}}

@INPROCEEDINGS{crt1,
  author={GAN, Lu and Liu, Hongqing},
  booktitle={2020 IEEE 11th Sensor Array and Multichannel Signal Processing Workshop (SAM)}, 
  title={High Dynamic Range Sensing Using Multi-Channel Modulo Samplers}, 
  year={2020},
  volume={},
  number={},
  pages={1-5},
  doi={10.1109/SAM48682.2020.9104340}}

@article{crt2,
  title={Asynchronous Multi-Channel USF: Modified CRT for Modulo Unfolding},
  author={Guo, Ruiming and Bhandari, Ayush},
  journal={arXiv preprint arXiv:2606.21012},
  year={2026}
}

@ARTICLE{crt+hod,
  author={Shen, Chutong and Yan, Wenyi and Zhang, Yimin D. and Gan, Lu},
  journal={IEEE Signal Processing Letters}, 
  title={Integrating Robust CRT With Signal Unwrapping for Modulo Sampling}, 
  year={2026},
  volume={33},
  number={},
  pages={2285-2289},
  doi={10.1109/LSP.2026.3696895}}

@ARTICLE{6k+4,
  author={Guo, Ruiming and Zhu, Yuliang and Bhandari, Ayush},
  journal={IEEE Transactions on Signal Processing}, 
  title={Sub-Nyquist USF Spectral Estimation: $K$ Frequencies With $6K+4$ Modulo Samples}, 
  year={2024},
  volume={72},
  number={},
  pages={5065-5076},
  doi={10.1109/TSP.2024.3469068}}

@INPROCEEDINGS{two-channel,
  author={Yan, Wenyi and Gan, Lu and Zhang, Yimin D.},
  booktitle={ICASSP 2025 - 2025 IEEE International Conference on Acoustics, Speech and Signal Processing (ICASSP)}, 
  title={Threshold Sensitivity in Two-Channel Modulo ADCs: Analysis and Robust Reconstruction}, 
  year={2025},
  volume={},
  number={},
  pages={1-5},
  doi={10.1109/ICASSP49660.2025.10888047}}

@INPROCEEDINGS{1bit1,
  author={Graf, Olga and Bhandari, Ayush and Krahmer, Felix},
  booktitle={2024 International Workshop on the Theory of Computational Sensing and its Applications to Radar, Multimodal Sensing and Imaging (CoSeRa)}, 
  title={Improved Recovery Guarantees for One-Bit Unlimited Sampling}, 
  year={2024},
  volume={},
  number={},
  pages={52-55},
  doi={10.1109/CoSeRa60846.2024.10720358}}

@ARTICLE{1bit2,
  author={Eamaz, Arian and Mishra, Kumar Vijay and Yeganegi, Farhang and Soltanalian, Mojtaba},
  journal={IEEE Transactions on Signal Processing}, 
  title={UNO: Unlimited Sampling Meets One-Bit Quantization}, 
  year={2024},
  volume={72},
  number={},
  pages={997-1014},
  doi={10.1109/TSP.2024.3356253}}

@book{jordan1965calculus,
  title={Calculus of finite differences},
  author={Jord{\'a}n, K{\'a}roly},
  volume={33},
  year={1965},
  publisher={American Mathematical Soc.}
}

@InProceedings{resnet,
author = {He, Kaiming and Zhang, Xiangyu and Ren, Shaoqing and Sun, Jian},
title = {Deep Residual Learning for Image Recognition},
booktitle = {Proceedings of the IEEE Conference on Computer Vision and Pattern Recognition (CVPR)},
month = {June},
year = {2016}
}












\newpage

 





\end{document}